\documentclass[twocolumn]{aastex631}

\shorttitle{Probing Baryonic Feedback with Fast Radio Bursts}
\shortauthors{Konietzka et al.}

\usepackage{amsmath}
\usepackage{mathrsfs}
\usepackage{multirow}
\usepackage{enumitem}

\newcommand{\DM}{\,\mathrm{pc}\,\mathrm{cm}^{-3}}
\newcommand{\Mpch}{\,h^{-1}\,\mathrm{Mpc}}

\newcommand{\MS}{\,\mathrm{M}_{\odot}}

\usepackage{float}
\usepackage{placeins}
\usepackage{longtable}   
\usepackage{booktabs}    
\usepackage{natbib}      

\usepackage{xspace}

\begin{document}

\title{Probing Baryonic Feedback with Fast Radio Bursts: \\ Forward Modeling Dispersion Measures across Hydrodynamical Simulations}

\author[0000-0001-8235-2939]{Ralf M. Konietzka}
\altaffiliation{\href{mailto:ralf.konietzka@cfa.harvard.edu}{ralf.konietzka@cfa.harvard.edu}}
\affiliation{Center for Astrophysics $\mid$ Harvard \& Smithsonian, 60 Garden St., Cambridge, MA 02138, USA}

\author[0000-0002-2929-3121]{Daniel J. Eisenstein}
\affiliation{Center for Astrophysics $\mid$ Harvard \& Smithsonian, 60 Garden St., Cambridge, MA 02138, USA}

\author[0000-0002-6648-7136]{Vadim A. Semenov}
\affiliation{Center for Astrophysics $\mid$ Harvard \& Smithsonian, 60 Garden St., Cambridge, MA 02138, USA}

\author[0000-0003-1811-8915]{Oliver Zier}
\affiliation{Center for Astrophysics $\mid$ Harvard \& Smithsonian, 60 Garden St., Cambridge, MA 02138, USA}

\author[0000-0002-7587-6352]{Liam Connor}
\affiliation{Center for Astrophysics $\mid$ Harvard \& Smithsonian, 60 Garden St., Cambridge, MA 02138, USA}

\author[0000-0001-5976-4599]{Volker Springel}
\affiliation{Max-Planck-Institut für Astrophysik, Karl-Schwarzschild-Str. 1, D-85748, Garching, Germany}

\author[0000-0003-2842-9434]{Romeel Dav\'{e}}
\affiliation{Institute for Astronomy, University of Edinburgh, Royal Observatory, Edinburgh, EH9 3HJ, UK}
\affiliation{Department of Physics and Astronomy, University of the Western Cape, Bellville, Cape Town 7535, South Africa}

\author[0000-0001-6950-1629]{Lars Hernquist}
\affiliation{Center for Astrophysics $\mid$ Harvard \& Smithsonian, 60 Garden St., Cambridge, MA 02138, USA}

\begin{abstract}

By tracing the ionized gas density, fast radio burst (FRB) dispersion measures (DMs) open a new window on baryonic feedback models in cosmological simulations.
Forward modeling the FRB host and cosmic web DMs in TNG, Illustris, and Simba, we show that the shape of the DM distribution is a sensitive diagnostic of feedback.
Stronger feedback, as in Illustris and Simba, removes baryons from halos more efficiently and results in a smaller cosmic DM variance and a lower host DM than the moderate feedback in TNG.
Within the cosmic web, diffuse gas carries most of the mean DM, foreground halos of $10^{12}$--$10^{13.5}\,\mathrm{M}_{\odot}$ dominate the distribution width, and more massive halos populate the high-DM tail.
We compare the simulations with localized FRBs using a direct, model-agnostic approach and an indirect decomposition approach based on a new model for the cosmic DM distribution, $p(\mathrm{DM}|z)$.
For \mbox{$10^{11}$--$10^{12.5}\,\mathrm{M}_{\odot}$} halos, probed by the host, TNG provides an upper bound on the amount of ionized gas.
For \mbox{$10^{12}$--$10^{13.5}\,\mathrm{M}_{\odot}$} halos, the cosmic DM distribution is consistent with TNG ($<1\sigma$), but disfavors the stronger gas redistribution in Simba and Illustris at $2$--$3\sigma$, and a no-feedback scenario at $3\sigma$.
Constraints above $10^{13.5}\,\mathrm{M}_{\odot}$ remain uncertain, as they depend on the sparsely sampled high-DM tail and the assumed distribution shape.
We attribute the previously reported preference for strong feedback to modeling choices that are not supported by the simulations.
Our results establish FRBs as a direct probe of baryonic feedback across a broad halo mass range, complementary to kSZ and X-ray observations.

\end{abstract}

\keywords{Cosmology; Radio bursts; Magnetohydrodynamical simulations; Intergalactic medium; Large-scale structure of the universe; Active galactic nuclei; Cosmic web}

\section{Introduction}\label{sec:intro}

Baryonic feedback, the collective influence of stellar winds, supernovae, and active galactic nuclei (AGN) on the surrounding gas, is a fundamental driver of galaxy evolution and the large-scale structure.
These processes redistribute baryons within and well beyond dark matter halos \citep[e.g.,][]{Vogelsberger_2013_Illustris, Pillepich_2018_TNGmethods, Weinberger_2017_TNGmethods, Dave_2019}, suppressing matter clustering on nonlinear scales \citep[e.g.,][]{vanDaalen_2011, Chisari_2018, Schneider_2019}, and directly affect cosmological observables such as weak gravitational lensing and the Sunyaev-Zel'dovich effect \citep[e.g.,][]{Semboloni_2011, Schaan_2021, Bigwood_2024, Hadzhiyska_2025}.
Despite its central importance, the underlying physics of feedback remains poorly constrained, owing to the multiphase nature of galactic outflows, the wide dynamic range of scales involved, and the difficulty of observing diffuse gas directly.

\begin{figure*}[]
    \centering
    \includegraphics[width=\textwidth]{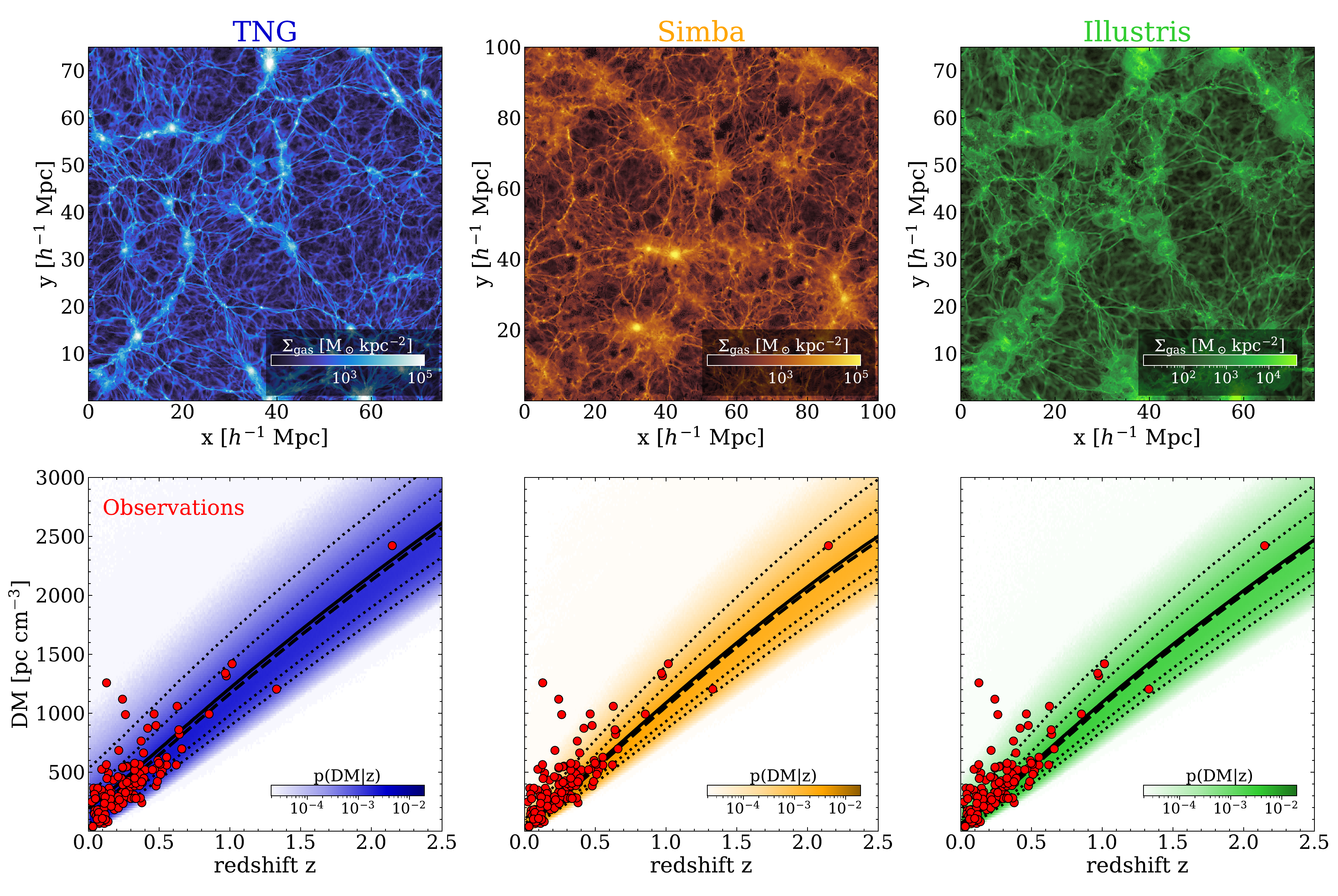}
    \caption{\textbf{Comparing TNG, Simba, and Illustris in terms of gas surface densities and the DM-redshift relation.}
    \textbf{Upper panels:} Projected gas surface density $\Sigma_\mathrm{gas}$ through a slice of each simulation box at $z = 0$, for TNG  (blue), Simba (orange), and Illustris (green).
    All models show dense halos at filament nodes and diffuse gas tracing the large-scale structure. 
    However, we see a more diffuse and homogeneous gas distribution in Illustris and Simba compared to TNG, reflecting their different baryonic feedback, which expels gas more aggressively from halos into the surrounding medium.
    \textbf{Lower panels:} We present the result of our direct forward modeling approach, by comparing the DM-redshift relation for each simulation (for details, see Section \ref{sec:comparison}). The color code is the same as in the upper panels. 
    The current sample of localized FRB observations is shown in red.
    The solid line displays the mean and the dashed line the median.
    The dotted lines show the $16/84$ and $5/95$ percentiles of the simulated DM distributions, respectively. 
    The differences in the width of the DM distribution across simulations directly reflect the underlying feedback prescriptions, with stronger feedback producing a narrower distribution, and weaker feedback a wider one (for details, see Section \ref{sec:DMdistribution}).}
    \label{fig:1_direct_overview}
\end{figure*}

State-of-the-art cosmological hydrodynamical simulations have become important tools for studying these processes, offering a self-consistent framework for the coupled evolution of dark matter, galaxies, and the diffuse baryon field \citep{Vogelsberger_2014Nat, Nelson_2019_TNGrelease, Dave_2019}.
However, because the relevant physical processes operate far below the resolution limits of cosmological volumes, they must be captured through phenomenological subgrid models.
These prescriptions differ substantially in how and where energy is deposited, how efficiently it couples to the ambient medium, and how far gas is ultimately transported from halos \citep[see, e.g.,][for a review]{Vogelsberger_2020}.
The result is a significant variation in predicted baryon distributions across simulation suites with no single model conclusively preferred by observations \citep{VillaescusaNavarro_2021_CAMELS}.

Constraining feedback therefore requires direct observational tracers of the baryon distribution within and beyond galaxies.
X-ray observations of hot gas in groups and clusters \citep[e.g.,][]{Popesso_2026} and measurements of the thermal and kinetic Sunyaev-Zel'dovich (tSZ/kSZ) effects \citep[e.g.,][]{Schaan_2021, Bigwood_2024, Hadzhiyska_2025} have begun to discriminate between feedback models and hint at stronger-than-moderate feedback.
However, X-ray and tSZ constraints are most sensitive to hot, dense gas in massive halos, while kSZ measurements are so far limited to stacks around massive galaxies and do not directly probe gas far from halos, such as in filaments.

Fast radio bursts (FRBs) offer a complementary and uniquely direct probe of this gas.
Predominantly cosmological in origin \citep{Thornton_2013}, FRBs are millisecond-duration radio transients \citep{Lorimer_2007}. 
As their signals propagate through ionized gas, lower frequencies
are delayed relative to higher frequencies.
The magnitude of this dispersive delay is characterized by the
dispersion measure (DM), which encodes the free-electron content along the line of sight, making FRBs powerful probes of the cosmic gas distribution \citep{Cordes_review2019}.

For localized FRBs, where the host galaxy redshift is independently measured, the extragalactic DM is a direct tracer of the integrated baryon content between us and the burst origin \citep{Macquart_2020}.
This has been exploited to measure the cosmic baryon density and the Hubble constant \citep[e.g.,][]{Macquart_2020, Hagstotz_2022, James_2022} and to trace the baryonic content of the large-scale structure of the Universe \citep[e.g.,][]{McQuinn_2014, Madhavacheril_2019, Hsu_2025, Hussaini_2025}.

The scatter of the DM-redshift relation is particularly sensitive to the clumpiness of the baryon distribution and therefore to baryonic feedback \citep{Macquart_2020}.
Strong feedback expels gas from halos into the intergalactic medium (IGM), smoothing the baryon field and reducing the variance.
In contrast, weak feedback retains more gas in dense structures, thereby increasing the scatter.
\citet{Connor_2024} exploited this signal using a TNG-informed model to constrain the amount of baryons located in halos relative to those in the IGM.
Building upon this, \citet{Reischke_2025} used a parametric model \citep{Mead_2020} calibrated against the BAHAMAS \citep{McCarthy_2017} simulation suite to perform a measurement of baryonic feedback with FRBs, finding a preference for stronger-than-moderate feedback.
\citet{Sharma_2026} carried out a complementary analysis using the BCemu halo emulator \citep{Giri_2021, Schneider_2015, Schneider_2019}, reaching the conclusion that the observed FRBs are consistent with a strong feedback scenario.

A critical limitation shared by these studies is their reliance on parametric models of the DM distribution, which introduces assumptions about the shape of the DM PDF and the redshift evolution of the host DM contribution.
More fundamentally, no study has yet performed a direct and systematic forward-modeled comparison of multiple feedback prescriptions against observational FRB data.
It therefore remains unclear which aspects of the DM distribution carry the most discriminating power between models, which halo mass ranges FRB DMs are most sensitive to, how the host and cosmic web contributions can be jointly or separately constrained, and what systematic biases affect the inference.
Addressing these questions requires a physically motivated forward model that accounts for all DM contributions, including the host galaxy, the IGM and intersecting foreground halos, together with a careful characterization of the assumptions that enter any comparison with data.

Here, we develop and apply such a framework.
We forward model the full extragalactic DM distribution for three cosmological hydrodynamical simulations spanning a wide range of feedback strengths, TNG, Illustris and Simba, and compare the resulting mock FRB signals with current observational data using two complementary approaches.

This paper is structured as follows.
We introduce all of the analyzed simulations in Section~\ref{sec:sims}.
Section~\ref{sec:forwardmodel} presents our forward modeling framework for the cosmic web and the host halo.
We analyze how the different feedback prescriptions imprint on the DM distribution in Section~\ref{sec:DMdistribution}.
Based on that, in Section~\ref{sec:DMmodel}, a new analytic model for $p(\mathrm{DM}|z)$ capable of describing all three simulations simultaneously is introduced. 
In Section~\ref{sec:comparison}, we compare our simulated results with a localized FRB sample and derive constraints on baryonic feedback.
We summarize our conclusions in Section~\ref{sec:conclusions}.

\begin{figure*}[]
    \centering
    \includegraphics[width=1.0\textwidth]{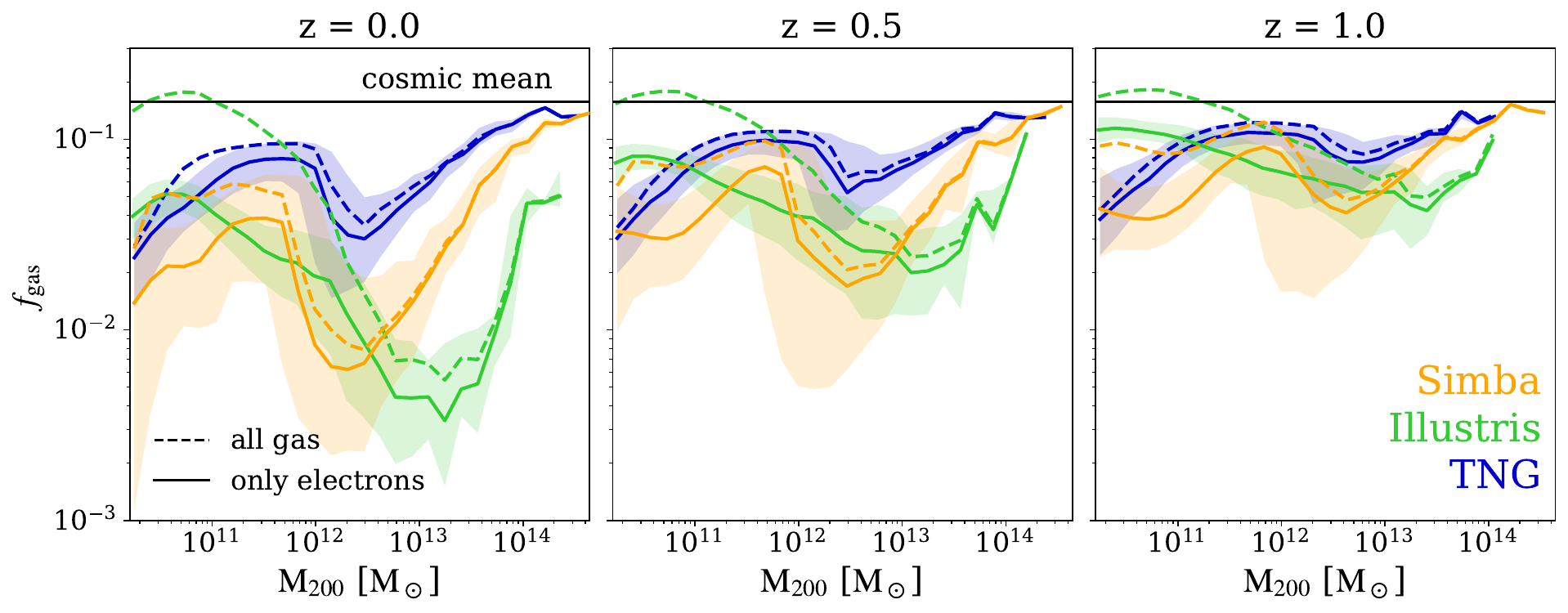}
    \caption{\textbf{Halo gas and electron fractions across redshift and simulation suites.}
    We show the gas fraction within $r_{200}$ as a function of halo mass $M_{200}$ at $z=0$, $0.5$ and $1$, from left to right, for TNG in blue, Illustris in green and Simba in orange.
    Dashed lines include all gas, solid lines only the gas that contributes free electrons, i.e., the ratio of the free electron mass within $r_{200}$ to the fully ionized gas mass.
    The shaded bands show the scatter ($16$th to $84$th percentile) between halos.
    At $z=0$ the electron fraction reaches its minimum at around $2$ to $3\times10^{12}\MS$ in TNG and Simba, and at around $2\times10^{13}\MS$ in Illustris.
    Above about $10^{11}\MS$ TNG has the highest electron fractions.
    Comparing Illustris to Simba, we see that Simba has larger electron fractions above approximately $10^{12.5}\,\MS$ at $z=0$ and above $10^{13}\,\MS$ at $z=0.5$ and $1.0$. 
    In contrast, Illustris is more electron-enriched for lower mass halos.
    The differences between the three simulations decrease towards $z=1.0$.
    \label{fig:2_fgas_M200}}
\end{figure*}

\section{Hydrodynamical Simulations}\label{sec:sims}

In the following sections we describe the three cosmological hydrodynamical simulations, TNG, Illustris, and Simba, that are the subject of our analysis.

\subsection{General Description and Underlying Parameters}\label{subsec:general_parameters}

Illustris \citep{Vogelsberger_2014Nat, Vogelsberger_2014, Genel_2014, Nelson_2015, Sijacki_2015} was performed with the moving-mesh code \textsc{Arepo} \citep{Springel_2010_Arepo} in a periodic box with side length $75\,\Mpch$.
Based on $1820^3$ gas cells, together with the same number of dark matter particles, the simulation
has a dark matter mass resolution of $m_\mathrm{DM} = 6.26 \times 10^6\,\MS$ and an approximate gas mass resolution of $m_\mathrm{gas} = 1.26 \times 10^6\,\MS$.
The underlying cosmology is described by $\Omega_\mathrm{m} = 0.2726$, $\Omega_\Lambda = 0.7274$, $\Omega_{b} = 0.0456$ and $h = 0.704$, consistent with the WMAP-9 results \citep{Hinshaw_2013}.

Building upon Illustris, IllustrisTNG \citep[TNG;][]{Pillepich_2018_TNG, Springel_2018_TNG, Marinacci_2018_TNG, Naiman_2018_TNG,Nelson_2018_TNG,Nelson_2019_TNGrelease} employs a revised physical model \citep{Weinberger_2017_TNGmethods, Pillepich_2018_TNGmethods} and includes ideal magnetohydrodynamics \citep{Pakmor_2011_magnetic, Pakmor_2013_magnetic, Pakmor_2014_magnetic}.
The cosmological parameters of TNG are based on Planck 2015 \citep{Planck_2016}, namely $\Omega_\mathrm{m} = 0.3089$, $\Omega_\Lambda = 0.6911$, $\Omega_{b} = 0.0486$ and $h = 0.6774$.
The focus of this work is the \mbox{TNG300-1} run, performed in a box with a side length of $205\,\Mpch$.
With $2500^3$ dark matter particles and the same number of gas cells, this run reaches mass resolutions of \mbox{$m_\mathrm{DM} = 5.9 \times 10^7\,\MS$} and $m_\mathrm{gas} = 1.1 \times 10^7\,\MS$.

Simba \citep{Dave_2019} is based on $2\times1024^3$ dark matter and gas particles within a periodic box with a side length of $100\,h^{-1}\,\mathrm{Mpc}$, resulting in particle masses of $m_\mathrm{DM} = 9.58 \times 10^{7}\,\MS$ and $m_\mathrm{gas} = 1.82 \times 10^{7}\,\MS$.
The simulation uses the meshless finite-mass method of \textsc{Gizmo} \citep{Hopkins_2015} and assumes a flat $\Lambda$CDM cosmology with $\Omega_\mathrm{m} = 0.3$, $\Omega_\Lambda = 0.7$, $\Omega_{b} = 0.048$ and $H_0 = 68\,\mathrm{km\,s^{-1}\,Mpc^{-1}}$ \citep{Dave_2019}.


\subsection{Different Feedback Strengths Across Simulations}\label{subsec:feedback_strength}

We show a slice through each of the three simulation volumes at $z=0$ in the upper panels of Figure \ref{fig:1_direct_overview}.
In addition, in Figure \ref{fig:2_fgas_M200} we present the halo gas fractions in each simulation as a function of halo mass.
The panels reveal that each simulation distributes its baryons across the cosmic web in its own way.
These discrepancies between the simulations are caused by the subgrid physics: the baryonic models and the free parameters that control stellar and AGN feedback differ substantially between TNG, Illustris, and Simba.
We describe the details of the underlying models in this section.

Throughout this work, when referring to the strength of feedback, we mean specifically its effectiveness at redistributing baryons away from their halos.
With this definition TNG represents a moderate-feedback simulation, while Illustris and Simba exhibit comparatively strong feedback.
As we describe in detail later, the specific order of the three simulations by feedback strength depends on halo mass.

The stellar feedback in Illustris is implemented following \citet{Vogelsberger_2013_Illustris}.
Star-forming gas is described by the two-phase interstellar medium model of \citet{Springel_Hernquist_2003}, and galactic winds are launched as kinetic outflows that are 
temporarily decoupled from hydrodynamic interactions.
The wind velocity scales with the local dark matter velocity dispersion, and the mass loading factor scales with its inverse square, such that stellar winds remove gas most efficiently from low-mass halos.

The AGN feedback in Illustris follows \citet{DiMatteo_2005}, \citet{Springel_2005}, and \citet{Sijacki_2007}.
Black holes are seeded in sufficiently massive halos and grow through Eddington-limited Bondi--Hoyle accretion.
Two main feedback modes are distinguished by the black hole Eddington ratio with a threshold at $0.05$. 
At high accretion rates, in the so-called quasar mode, thermal energy is injected continuously into the surrounding gas. 
At low accretion rates, a radio mode injects hot bubbles into the surrounding halo gas, mimicking the large-scale effects of radio jets.
In addition, a radiative mode modifies the net cooling rate of the gas near actively accreting black holes \citep{Vogelsberger_2013_Illustris}.

The radio mode is particularly effective at removing baryons from group-scale halos, resulting in very low gas fractions particularly in halos with masses between $10^{13}$ and $10^{14}\,\MS$ \citep{Genel_2014, Sijacki_2015}.
It is this strong expulsion of gas from halos that places Illustris in the strong-feedback category in this work.
We see this effect in Figure \ref{fig:2_fgas_M200} where the gas fractions in Illustris are displayed in green as a function of halo mass.

In TNG, the stellar feedback model was revised relative to Illustris \citep{Pillepich_2018_TNGmethods}.
Galactic winds remain kinetic and hydrodynamically decoupled, but are launched isotropically.
The wind velocity now also depends on redshift, and has an imposed lower limit.
The available wind energy decreases with increasing metallicity of the star-forming gas.
Together with the other revisions to the TNG galaxy-formation model, these changes improve the agreement with the observed galaxy stellar mass function and galaxy sizes.

The most significant change relative to Illustris concerns AGN feedback \citep{Weinberger_2017_TNGmethods}.
At high accretion rates, a thermal mode similar to the Illustris quasar mode continuously injects energy into the neighboring gas cells.
The radio bubble mode, however, is replaced by a kinetic feedback mode that operates below an Eddington ratio threshold that grows with black hole mass.
In this mode, energy is accumulated until a threshold is reached and then released as a momentum kick to the surrounding gas in a random direction, so that the injection is isotropic when averaged over many events.
This revision substantially reduces the expulsion of gas apparent in Illustris, resulting in higher halo gas fractions above $10^{12}\MS$, while quenching massive galaxies efficiently.
We show the resulting gas fractions as a function of halo mass in Figure \ref{fig:2_fgas_M200} in blue.

The stellar feedback in Simba is implemented using kinetic, temporarily hydrodynamically decoupled, two-phase galactic winds \citep{Dave_2019}.
The wind velocity scales with the circular velocity of the galaxy \citep{Muratov_2015}.
The mass loading factor is modeled with a broken power law, decreasing with increasing stellar mass \citep{AnglesAlcazar_2017}, such that the stellar feedback acts more strongly in low-mass galaxies compared to massive ones.

The AGN feedback in Simba operates in three modes \citep{Dave_2019}.
At high Eddington ratios, beyond $0.2$, in the so-called radiative mode, kinetic winds are produced with a velocity that increases with black hole mass.
Simba switches to a jet mode at low Eddington ratios as long as the black hole has a sufficiently high mass.
The jet outflow velocity is set to increase with decreasing Eddington ratio until the Eddington ratio has reduced to $2\%$.
Gas launched in the jet mode is additionally heated to approximately the virial temperature of the halo.
The outflows in both the radiative and jet modes are bipolar and aligned with the angular-momentum axis of the gas around the black hole.
An additional X-ray heating mode becomes active in gas-poor galaxies once the jet has reached its maximum velocity, supporting the suppression of residual star formation in otherwise quenched galaxies.
It is the jet mode in Simba that is the dominant mechanism evacuating baryons from halos \citep{Sorini_2022}, resulting in a reduction of the gas fraction shown in orange in Figure  \ref{fig:2_fgas_M200} at halo masses between $10^{12}$ and $10^{13} \MS$.

As discussed above, the differences between the three feedback models must be considered as a function of halo mass.
There is no simple ordering in which we can place the simulations as having uniformly weaker or stronger feedback overall.
Instead, the stellar and AGN feedback channels couple to and redistribute gas with different efficiencies across different halo-mass regimes.

From Figure \ref{fig:2_fgas_M200}, we infer that for halo masses above approximately $10^{11}\,\MS$, TNG generally has the largest electron fractions\footnote{Below $10^{12}\,\MS$, the total gas fractions in Illustris are higher than in TNG because a substantially larger fraction of the gas resides in the cold ISM with a comparatively low contribution to the free-electron density.}.
Comparing Illustris and Simba, we see that Simba has larger electron fractions above approximately $10^{12.5}\,\MS$ at $z=0$ and above $10^{13}\,\MS$ at $z=0.5$ and $1.0$. 
In contrast, Illustris is more electron enriched for lower mass halos.

These differences in the baryonic models affect both the amount of ionized gas retained within halos and its spatial redistribution into the surrounding intergalactic medium and cosmic web.
As we show in the following sections, these discrepancies leave distinctive imprints on the total extragalactic DM distribution, which we will separate into a host halo contribution and the amount of electrons accumulated when traversing through the large-scale cosmic web.

\section{Forward Modeling}\label{sec:forwardmodel}

The extragalactic DM distribution can be separated into two parts according to the location of the electrons that produce the signal.
The first is the contribution of the cosmic web, including foreground halos intersected along the line of sight. 
The second arises within the FRB host.
In this section, we describe how we model each component in hydrodynamical simulations, starting with the cosmic web contribution in Section~\ref{subsec:rt_cosmicweb} and followed by the host contribution in Section~\ref{subsec:rt_hosthalos}.
Based on that, in Section~\ref{sec:DMdistribution}, we discuss both components in the reverse order to study the imprints of baryonic feedback.

\newpage 

\subsection{Ray-tracing Through the Cosmic Web}\label{subsec:rt_cosmicweb}

The DM of an FRB at redshift $z$ is given by the integral of the free-electron density along the line of sight
\citep[see e.g.,][for details]{Ioka_2003}:
\begin{equation}\label{eq:general_DM}
  \mathrm{DM}(z) = \int \frac{n_e}{1+z}\, dl = \int n_{e,c}\,(1+z)\,d\chi,
\end{equation}
where $l$ is the proper distance, $\chi$ the comoving distance, $n_e$ the physical electron density, and $n_{e,c}$ the comoving electron density.
Evaluating this integral in cosmological simulations to build FRB catalogs requires care to avoid numerical biases.
In this work, we use the forward modeling framework of \citet{Konietzka_2025}, which keeps the errors arising from mock map generation at the percent level.
What sets this approach apart is how it evaluates the integral in equation~(\ref{eq:general_DM}).
Instead of sampling the electron density at discrete positions along the line of sight, the method explicitly determines the path length of each ray through individual Voronoi cells.

While the required mesh geometry for the ray-tracing is a feature of the hydrodynamic scheme used in Illustris and TNG (\textsc{Arepo}), it is not available for the particle-based gas representation in Simba.
Therefore, for Simba, we generate a Voronoi tessellation from the gas particle positions at each snapshot.
This provides us with a consistent representation of the gas density across all three suites.

Defining the electron density that enters the ray-tracing through equation (\ref{eq:general_DM}) requires special care, in particular for Simba.
We refer the reader to our companion paper \citep{Konietzka_2026a} for a detailed description of how we define the electron density in each simulation to obtain an unbiased estimate.

Another advantage of the framework of \citet{Konietzka_2025} is the way in which it extends the integration beyond the size of a single simulation volume.
Among the approaches described within \citet{Konietzka_2025}, we use the stacked ray-tracing method.
This method avoids repeated intersections with the same structures along a given line of sight, such that it recovers the higher-order moments of the DM distribution with percent-level accuracy.
We chose the stacked method over the continuous ray-tracing method due to the size of the simulation boxes.  
With some side lengths not exceeding $100\,\Mpch$ (see Section~\ref{subsec:general_parameters}), the continuous ray-tracing can introduce artificial distortions into the resulting DM maps, which we aim to avoid.

\subsection{Ray-tracing Through Host Halos}\label{subsec:rt_hosthalos}

The host contribution used in this work is derived in our companion paper \citep{Konietzka_2026a}.
We summarize the main steps here.

The nature of FRB progenitors is still debated.
While a burst localized to a globular cluster points to progenitors in old stellar populations \citep{Kirsten_2022_globcluster}, the observation of an FRB originating from a Galactic magnetar \citep{Bochenek_2020_magnetar, CHIME1935} suggests a formation channel linked to young stellar populations.
Following \citet{Konietzka_2026a}, we bracket the possible progenitor distributions by these two cases.
We include sources that follow the star formation rate (young progenitors such as magnetars) and sources that trace the stellar mass (old progenitors such as compact-object binaries).
This also implies that the two populations originate from different host halos.
Our young progenitors mainly reside in halos with masses of $10^{11}$--$10^{12.5}\,\MS$, while the old population extends to more massive halos, covering $10^{11}$--$10^{14}\,\MS$.

From each mock FRB, we trace a ray in a random direction up to a comoving distance of \mbox{$\chi_{\rm max} = 5\,\Mpch$}. 
The host DM is then defined as the DM accumulated along this segment minus the mean DM of random sightlines of the same length.
Gas cells above the star formation threshold are treated as fully neutral, such that the resulting host DMs should be viewed as lower limits.

Since, for instance, massive halos are usually found in dense filaments, we have to account for the correlation between the host and cosmic web contributions when performing their convolution \citep{Konietzka_2025}.
This correlation is already contained in the host DM defined here, as long as sightlines beyond $\chi_{\rm max}$ are statistically indistinguishable from random ones.
\citet{Konietzka_2025} quantified this by comparing rays that start at random positions with rays that effectively start at three virial radii from the centers of halos.
They found that the two DM distributions only differ at the percent level.
We therefore treat the host and cosmic web contributions as independent.

\begin{figure}[]
    \centering
    \includegraphics[width=\columnwidth]{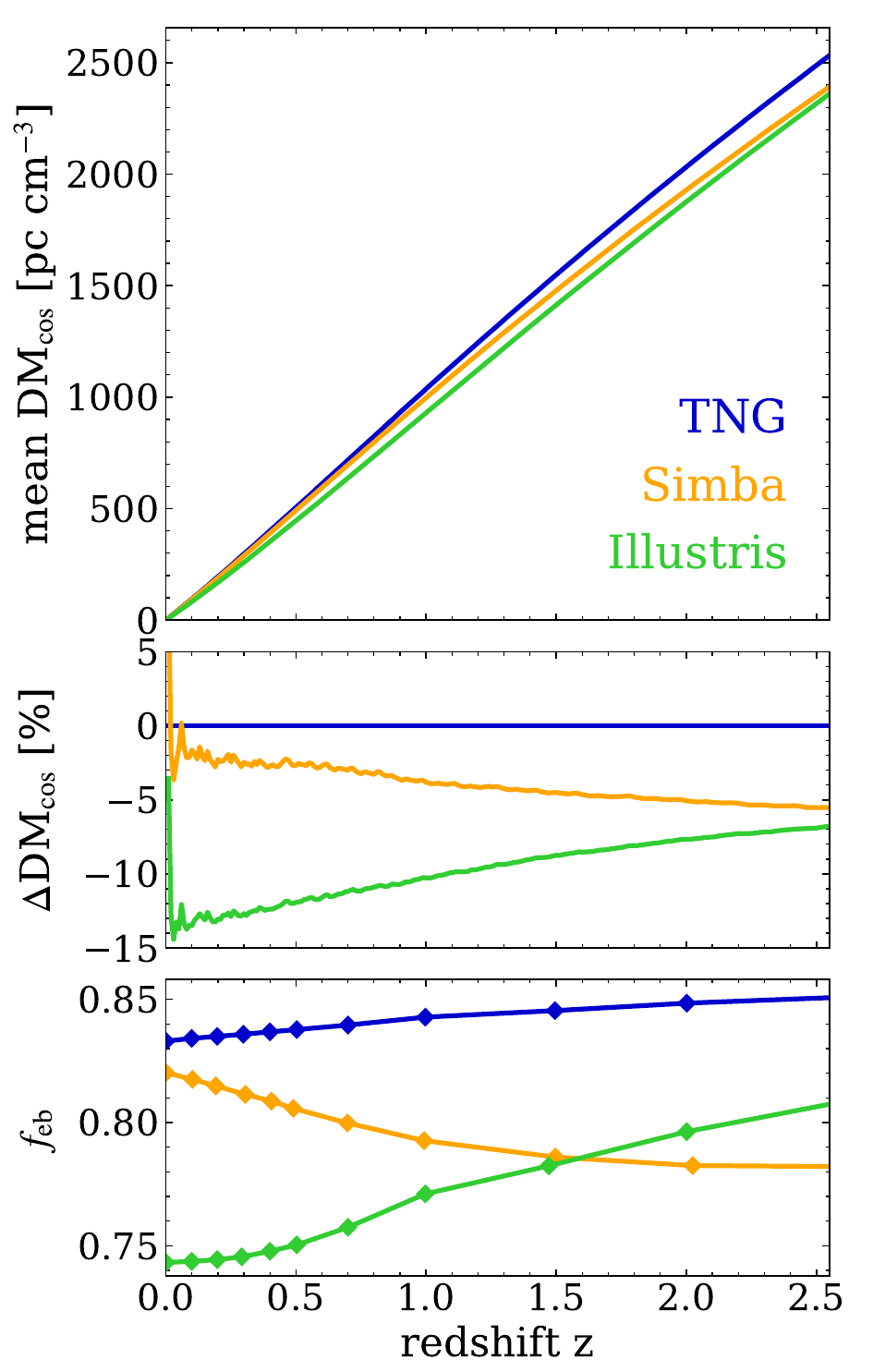}
    \caption{\textbf{The mean DM evolution.}
    \textbf{Upper panel:} We show the mean cosmic DM as a function of redshift for TNG in blue, Illustris in green and Simba in orange. 
    \textbf{Middle panel:} The mean residuals relative to TNG are presented.
    The offset of Illustris decreases from $13$ to $7$ percent with redshift, while that of Simba increases from $2$ to $6$ percent.
    \textbf{Lower panel:} We show the fraction of dispersive electrons, $f_{eb}(z)$, to which the mean evolution is directly proportional, with markers at the sampled snapshots.
    We see that the residual differences between the simulations are mainly driven by their distinct evolution of $f_{eb}(z)$.
    Simba is the only suite whose $f_{eb}(z)$ decreases with redshift, since its feedback heats a growing fraction of the cold gas with cosmic time.
    \label{fig:3_mean_DM_theory_sim}}
\end{figure}


\section{Imprints of Baryonic Feedback on the DM Distribution}\label{sec:DMdistribution}

Based on the methodology described in Section~\ref{sec:forwardmodel}, we now discuss how the different feedback implementations of the three simulations imprint on the DM distribution.
We proceed in the reverse order compared to Section~\ref{sec:forwardmodel}, starting with the host contribution (Section~\ref{subsec:hosthalo}), followed by the cosmic web (Section~\ref{subsec:cosmicweb}).
We then study in detail the crossings of foreground halos in Section~\ref{subsec:foreground_halos}, which turn out to dominate the variance of the cosmic web signal.
Finally, we compare the relative importance of the host and cosmic web contributions across redshift in Section~\ref{subsec:dominant_contribution}.

\newpage

\subsection{Host Halo Contribution}\label{subsec:hosthalo}

In our accompanying work \citet{Konietzka_2026a}, we find that at any fixed redshift, the host DM distribution is well approximated by a lognormal, whose median and width depend on the feedback model implemented in the simulation.

At low redshifts, the median host DM is highest in TNG for both progenitor populations, followed by Illustris, while Simba exhibits the lowest median.
The percentile widths of the distributions, defined as half the difference between the $84$th and $16$th percentiles, follow the same trend.
TNG has the broadest PDF and Simba the narrowest, with Illustris in between.
Within each simulation, the host DM distributions of old progenitors have lower medians and are broader than those of young progenitors.

Furthermore, the median and the width of the host DM do not stay constant with redshift.
In all three simulations, the overall host contribution evolves with redshift following a broken power law.
The growth is slow for the moderate feedback of TNG and fast for the strong feedback of Illustris and Simba.
This contradicts the model most commonly assumed in the FRB literature, in which the rest-frame host DM does not evolve with redshift, so that the observed host DM declines as $(1+z)^{-1}$.

Overall, the host contribution orders the simulations from TNG via Illustris to Simba, an ordering that we contrast with the cosmic web contribution in Section~\ref{subsec:dominant_contribution}.

\begin{figure*}[]
    \centering
    \includegraphics[width=1.0\textwidth]{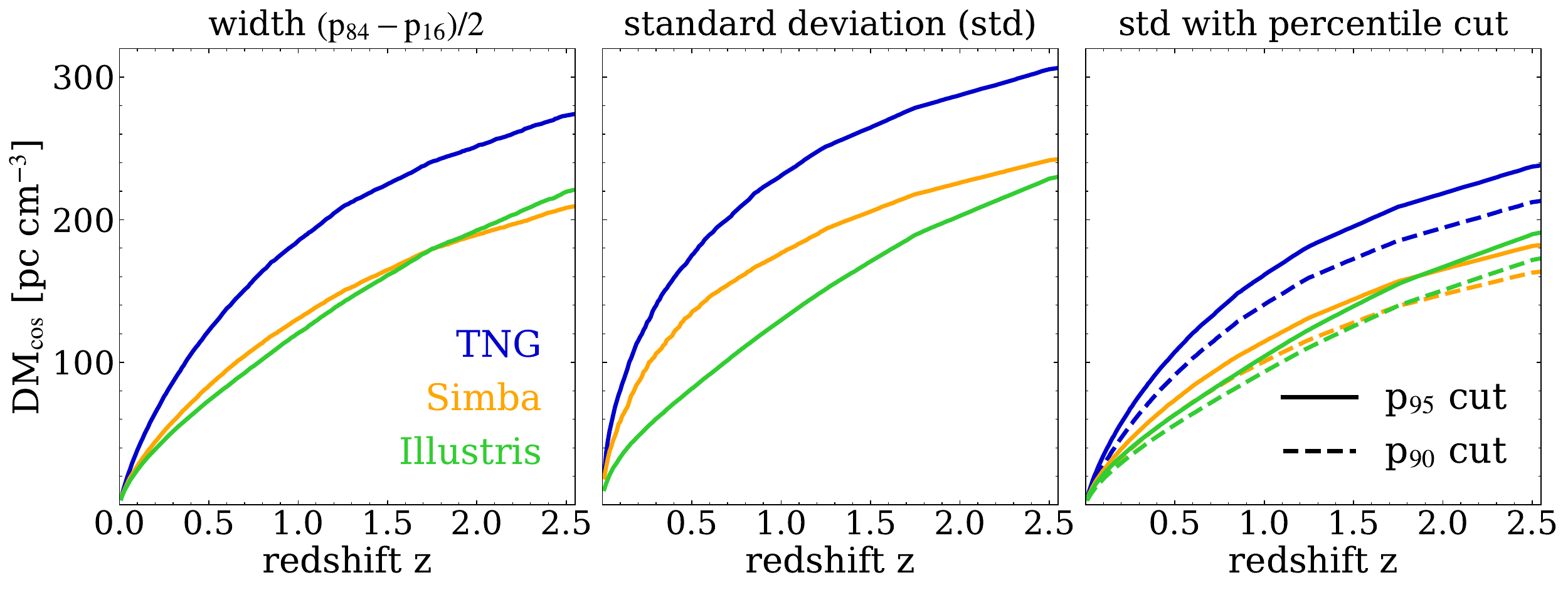}
    \caption{\textbf{The variance and percentile width of the cosmic DM distribution as a function of redshift.}
    From left to right the panels show the percentile width $(p_{84}-p_{16})/2$ of $\mathrm{DM_{cos}}$, its standard deviation, and the standard deviation after removing the highest $10\%$ and the highest $5\%$ of the sightlines, all as a function of redshift.
    Simba is shown in orange, TNG in blue, and Illustris in green.
    The standard deviation orders the suites from moderate to strong feedback, ranging from TNG to Simba to Illustris.
    However, the percentile width does not reproduce this ordering.
    Despite the fact that the standard deviations of Simba and Illustris differ by a factor of $1.5$ at $z\sim 1$, their widths agree to within a few percent.
    Removing the highest few percent of sightlines brings Simba down to the level of Illustris while leaving the relative position of TNG and Illustris almost unchanged.
    This identifies the extended high-DM tail of Simba as the origin of the variance difference (see also Figure~\ref{fig:5_pdf_z05}).
    Therefore, describing the cosmic web signal by its mean and variance alone results in a representation that inherits the properties of only a few percent of the sightlines. 
    When the sightlines in the high DM regime are not sufficiently sampled, conclusions about the corresponding halo mass regime (see Figure \ref{fig:7_DMfraction_halomass}) will be uncertain and biased.
    \label{fig:4_std_IGM_comp}}
\end{figure*}

\subsection{The Cosmic Web}\label{subsec:cosmicweb}

We now shift our focus towards the cosmic web contribution, $\mathrm{DM_{cos}}$.
In this case, the FRB sightlines are influenced by two major components: the IGM, with filamentary structures passing through cosmic voids, and the crossings of foreground halos.
As described in \citet{Konietzka_2025} and in Section~\ref{sec:DMmodel}, the mean cosmic web DM is proportional to the product $\Omega_b\,h$, which reflects the underlying cosmology. 
In addition, the mean of $\mathrm{DM_{cos}}$ scales with the ratio of dispersive electrons (i.e., free electrons that are neither locked in stars nor bound in neutral gas) to the total number of baryons, denoted by the function $f_{eb}(z)$. 

We present the mean DM evolution in the upper panel of Figure~\ref{fig:3_mean_DM_theory_sim}.
In the other panels of Figure~\ref{fig:3_mean_DM_theory_sim} we compare the residuals between the simulations with respect to TNG (middle panel) to the evolution of $f_{eb}(z)$ (lower panel).
We find that it is mainly the fraction of dispersive electrons, $f_{eb}(z)$, that dictates the differences between the simulations.
Illustris, due to the smallest value of $\Omega_b\,h$ and the lowest $f_{eb}(z)$, exhibits the smallest mean. 
In contrast, TNG is based on the largest value of $\Omega_b\,h$ and makes the most free electrons available, leading to the largest mean.
Simba lies between the two, and is the only simulation in which $f_{eb}(z)$ decreases with redshift.
While in all three simulations the number of electrons locked in stars increases with cosmic time, Simba's feedback heats a large fraction of its cold gas, such that the overall number of free electrons decreases with redshift.

We now examine the width of the $\mathrm{DM_{cos}}$ distribution.
To interpret it in light of the underlying physical model, let us first consider two simplified Universes: one in which all baryons are uniformly distributed, and one in which all baryons reside in halos.
In the first case, every line of sight that started at the same redshift would return the same DM.
In the second case, large regions of the sky would contain almost no halo, such that the DM at a given redshift could be extremely small, while a line of sight passing directly through an overdensity would yield a very large DM.
In other words, the more uniformly the cosmic baryons are distributed, the narrower is the resulting DM distribution.
This provides us with a direct link to the strength of feedback.
Stronger feedback removes more baryons from halos and distributes them more uniformly than moderate feedback, which narrows the distribution.

In the first panel of Figure~\ref{fig:4_std_IGM_comp} we show the percentile half-width between the 16th and the 84th percentiles of $\mathrm{DM_{cos}}$ across all three simulation suites, followed by the standard deviation, $\sigma_{\mathrm{DM}}$, in the second panel.
The right panel illustrates the standard deviation after removing the highest $10$ and $5$ percent of sightlines.
As expected from the discussion above, the standard deviation orders the simulation suites from moderate to strong feedback.
The moderate feedback implementation in TNG leads to the largest standard deviation, whereas the strong feedback in Simba and Illustris results in a smaller one.

\begin{figure}[]
    \centering
    \includegraphics[width=0.97\columnwidth]{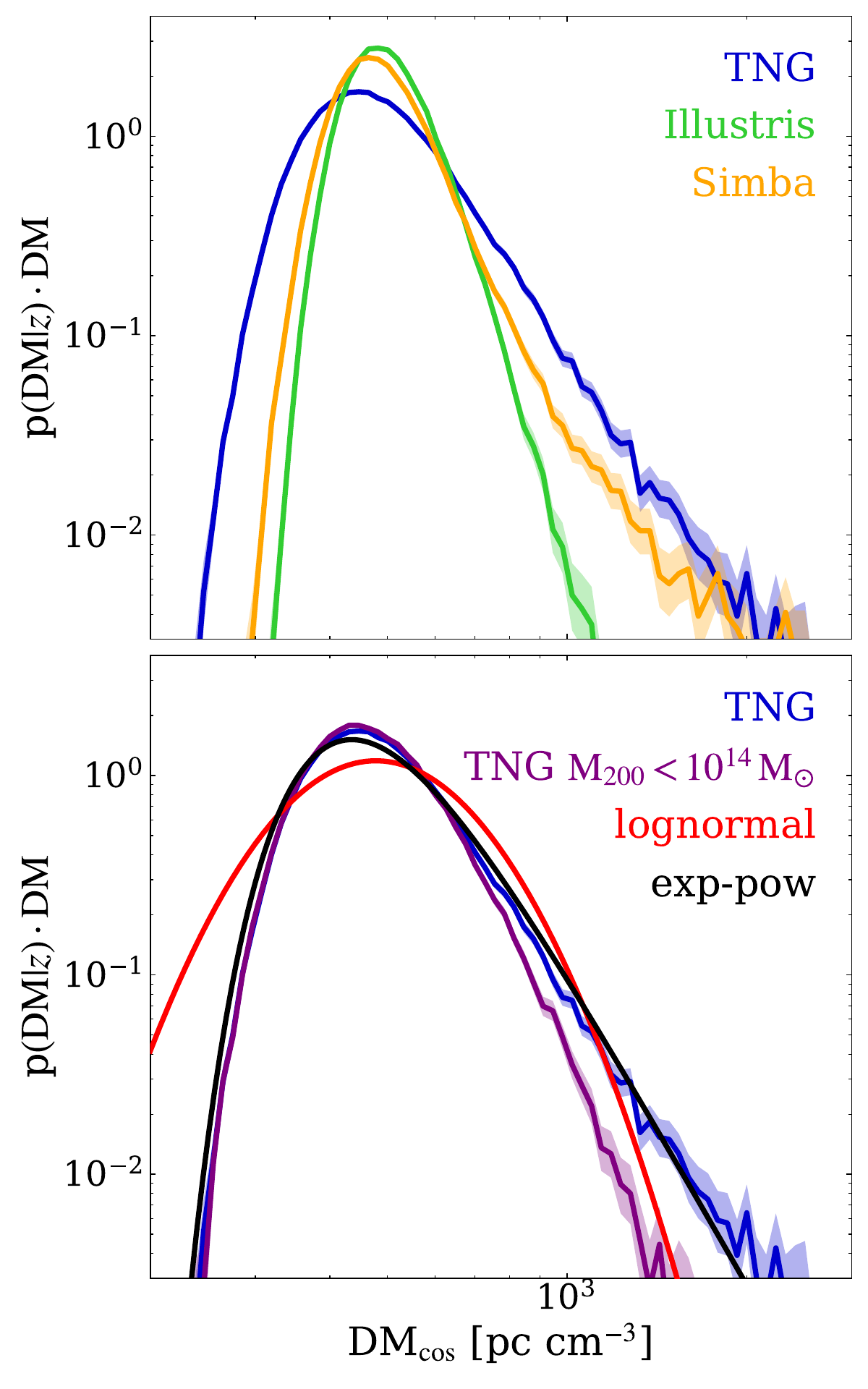}
    \caption{\textbf{The cosmic DM distribution function for different feedback models.}
    \textbf{Upper panel:} We show the distribution functions of $\mathrm{DM_{cos}}$ at $z=0.5$ for TNG (blue), Illustris (green), and Simba (orange), shifted to the same mean.
    The shaded bands give the Poisson uncertainty in each DM bin.
    TNG, which retains most baryons in its halos, has the widest core and a pronounced power-law tail towards high DM.
    Illustris and Simba have nearly identical narrow cores but differ in the tail: Illustris is cut off steeply near $10^{3}\DM$, mainly because of its evacuated group-scale halos, whereas the gas-rich halos above $10^{13.5}\MS$ in Simba produce its extended high-DM tail (see Section~\ref{subsec:foreground_halos}).
    \textbf{Lower panel:} We show TNG again in blue, together with TNG after removing all halos above $10^{14}\MS$ in purple.
    Without these halos, the extended tail disappears, which confirms that it is dominated by sightlines crossing the most massive halos.
    We also show an exp-pow fit (equation~\ref{eq:pdf_ep}, black) and a lognormal fit (red) to the full TNG distribution (see Sections~\ref{subsubsec:model_pdf_shape} and \ref{subsubsec:indirect_literature}).
    The exp-pow profile describes both the core and the tail very well.
    The lognormal, however, is too broad at low DM, falls off too steeply at high DM, and is therefore insensitive to the most massive halos.
    \label{fig:5_pdf_z05}}
\end{figure}

\begin{figure*}[]
    \centering
    \includegraphics[width=1.0\textwidth]{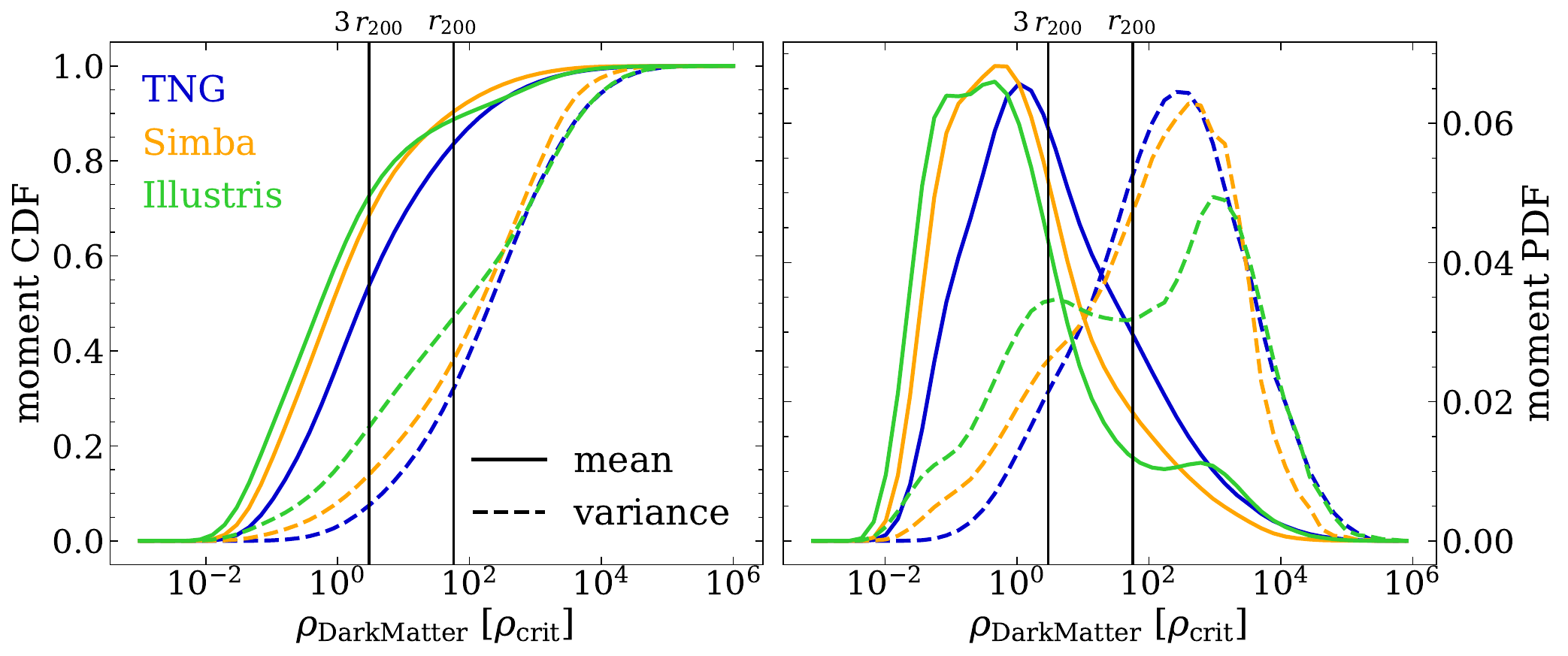}
    \caption{\textbf{The mean and variance of the cosmic web signal as a function of dark matter overdensity.}
    \textbf{Left panel:} We show the cumulative contribution to the mean (solid lines), and to the variance (dashed lines) of $\mathrm{DM_{cos}}$ as a function of the local dark matter density in units of the critical density at redshift $1.0$. 
    TNG is shown in blue, Simba in orange, and Illustris in green.
    The two vertical black lines mark the approximate local overdensity at $3\,r_{200}$ and at $r_{200}$, which across halo masses corresponds to $\rho\,\rho_\mathrm{crit}^{-1} \simeq 1.5$ to $3$ and $37$ to $60$.
    \textbf{Right panel:} We show the differential version of the same decomposition as in the left panel.
    We find that the mean is dominated by gas residing in low density environments.
    The mean's cumulative contribution has already reached over $80$ percent at $r_{200}$ in all three simulations.
    The variance behaves in the opposite way, with about three quarters or more of it accumulated at densities above the $3\,r_{200}$ threshold.
    The two moments therefore probe different regimes of the underlying gas distribution.
    \label{fig:6_norm_moments_rhocrit}}
\end{figure*}

However, the percentile width does not reproduce this ordering of the variance.
Simba and Illustris have nearly identical percentile widths, differing by only a few percent, while their standard deviations differ from each other by a factor of $1.5$ at redshift $z=1$.
As shown in the right panel, removing the highest few percent of sightlines brings the standard deviation of Simba down to the level of Illustris.
Simba's distribution therefore consists of a comparatively narrow core with an extended tail towards high DM, and this tail, concentrated in the highest $5$ to $10$ percent of sightlines, carries the difference.

This shape of the PDF can be seen directly in Figure~\ref{fig:5_pdf_z05}, which shows the full distribution function of $\mathrm{DM_{cos}}$ at $z=0.5$.
TNG shows the widest core with a pronounced power-law tail towards high DM.
Illustris and Simba have nearly identical narrow cores, in line with their similar percentile widths, but only Simba has an extended high-DM tail, which explains its larger standard deviation.

To better understand the shape of the distributions, we determine which parts of the cosmic web drive which parts of the PDF.
In Figure~\ref{fig:6_norm_moments_rhocrit}, we show the cumulative and differential contributions to the mean and to the variance of $\mathrm{DM_{cos}}$ as a function of the local dark matter density in units of the critical density $\rho_{\mathrm{crit}}(z)$.
We define the contribution of a density bin to the variance as the covariance between the DM arising in this bin and the total $\mathrm{DM_{cos}}$, normalized by the total variance.
We compute the local dark matter density for each gas cell by evaluating a cubic spline kernel over its nearest $64$ dark matter particles, which traces the environment of the gas that carries the signal.
To relate this density to halo radii, we assume that the dark matter follows an NFW profile \citep{Navarro_1996} with a concentration $c$ between $3$ and $10$, and map the radius $r = n\,r_{200}$ to the local overdensity via
\begin{equation}
    \frac{\rho(n, c)}{\rho_{\text{crit}}} = \frac{200\, c^2 (1 + c)}{3\,n\,(1 + nc)^2 \left((1 + c)\ln(1 + c) - c\right)}.
\end{equation}
At $r_{200}$ and $3\,r_{200}$, this yields $\rho\,\rho_{\mathrm{crit}}^{-1} \simeq 37$ to $60$ and $1.5$ to $3$, respectively, indicated by the two vertical lines in Figure~\ref{fig:6_norm_moments_rhocrit}.

We find that the mean is driven by low-density structures.
Its cumulative contribution already reaches over $80$ percent at $r_{200}$ in all three simulations.
In TNG, the cumulative contribution to the mean lies below those of Simba and Illustris, since a larger portion of its gas resides in denser regions.

The variance behaves in the opposite way: it is less sensitive to voids and filaments and is instead accumulated through crossings of foreground halos.
In all three simulations, about three quarters or more of it arises at densities above the $3\,r_{200}$ threshold, and its differential distribution peaks two to three orders of magnitude higher in density than that of the mean.
We conclude that the two moments probe different regimes of the underlying gas distribution.

\begin{figure}[]
    \centering
    \includegraphics[width=\columnwidth]{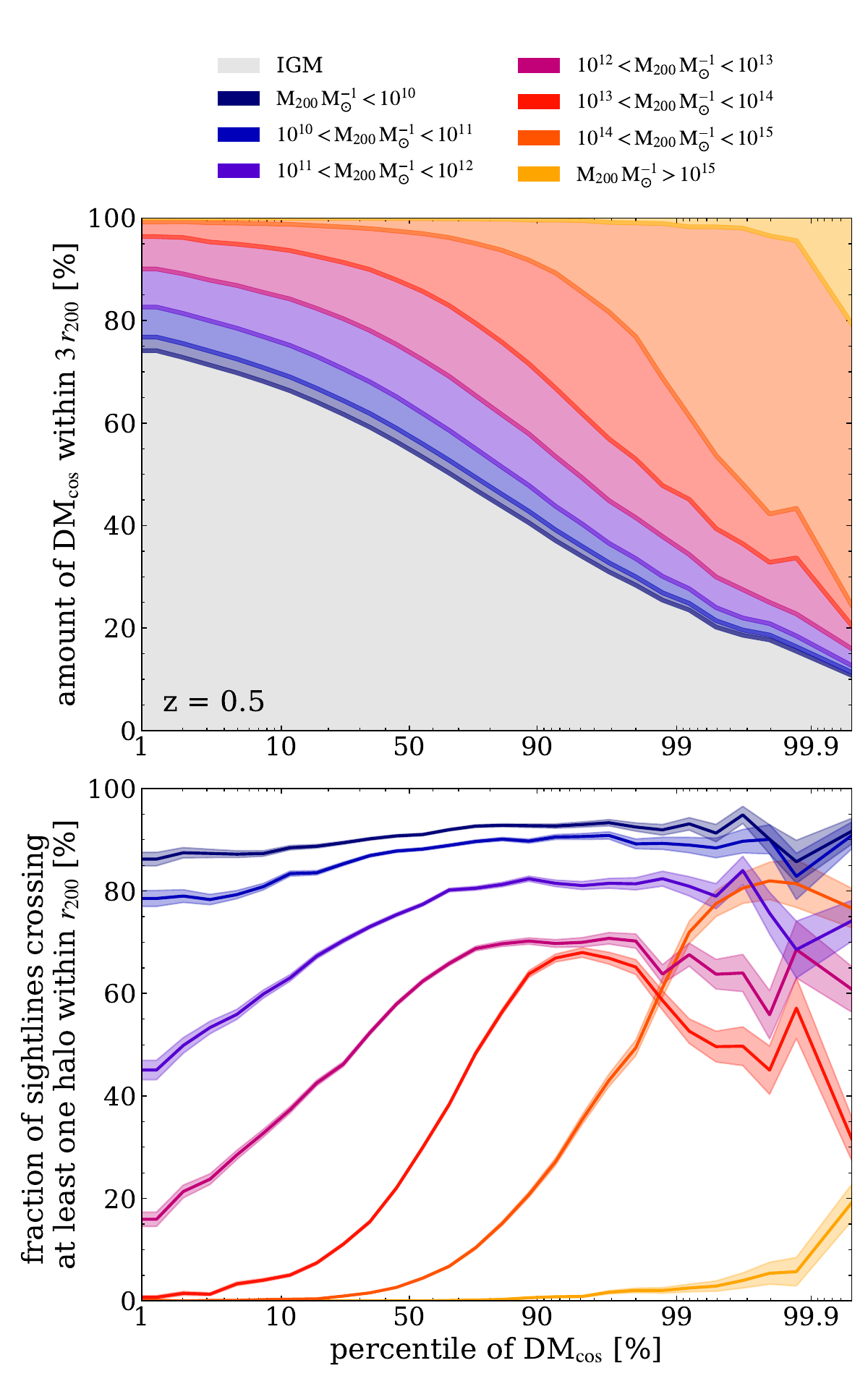}
    \caption{\textbf{Effect of different halo masses on the DM distribution.}
    \textbf{Upper panel}: We show the fraction of $\mathrm{DM_{cos}}$ contributed by a given halo mass regime within $3\,r_{200}$ across the percentiles of the DM distribution at redshift $0.5$ for TNG.
    We observe that halos with masses above $10^{13.5}\MS$ mainly affect the top $10\%$ of the distribution.
    Halos above $10^{14}\MS$ shift to even higher percentiles: they imprint on the top $5\%$ and dominate the top $2\%$.
    The core is shaped by the IGM and by halos below $10^{13.5}\MS$, among which halos above $10^{12}\MS$ contribute the most.
    Halos with masses above $10^{15}\MS$ result in the highest DM sightlines.
    However, we caution that due to the size of the simulation box, our sample of halos with masses above $10^{15}\MS$ is incomplete.
    \textbf{Lower panel}: We show the fraction of sightlines that cross at least one halo of a given mass across percentiles.
    \label{fig:7_DMfraction_halomass}}
\end{figure}

\begin{figure}[]
    \centering
    \includegraphics[width=0.93\columnwidth]{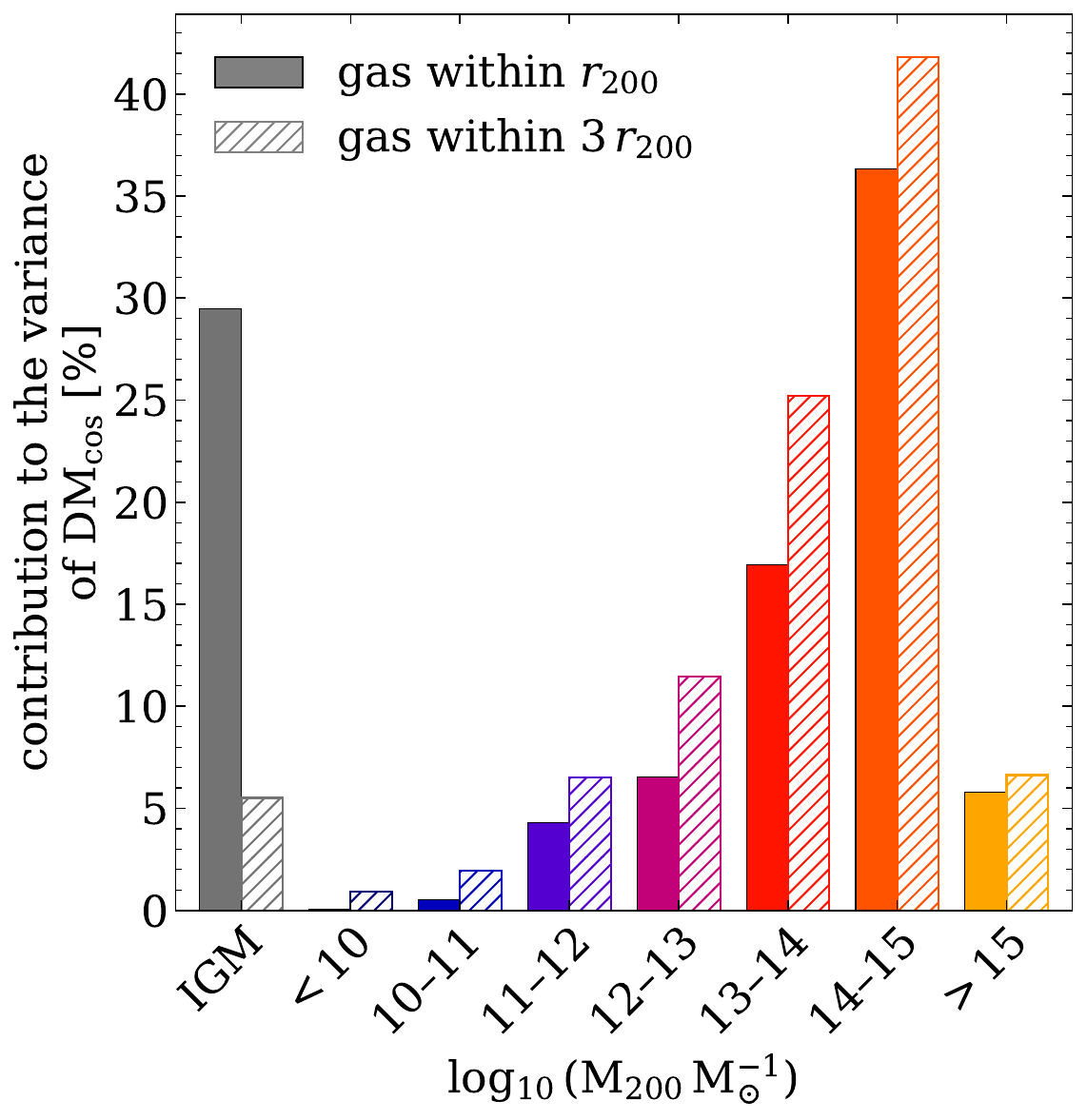}
    \caption{\textbf{The variance of the cosmic DM distribution as a function of halo mass.}
    We present the contribution of the IGM and of halos in different mass bins to the variance of $\mathrm{DM_{cos}}$ in TNG at $z = 0.5$.
    The contribution of each component is the covariance of its DM with the total $\mathrm{DM_{cos}}$, divided by the variance of $\mathrm{DM_{cos}}$.
    Filled bars assign gas within $r_{200}$, hatched bars gas within $3\,r_{200}$.
    The IGM is displayed in gray. 
    Halo mass bins, labeled in units of $\MS$, are shown in blue, purple, red, and orange with increasing mass.
    We see that halos with masses of $10^{14}$ to $10^{15}\MS$ contribute most, with about $40\%$.
    Due to the size of the simulation box, we caution that our sample of halos with masses above $10^{15}\MS$ is incomplete.
    \label{fig:8_std_contribution_halos_mass}}
\end{figure}


\subsection{The Role of Foreground Halos}\label{subsec:foreground_halos}

Since the variance of $\mathrm{DM_{cos}}$ is driven by foreground halos, we now determine which halo masses shape which part of the distribution.
We find that different mass scales imprint on different parts of the PDF.
The core is shaped by the IGM and by halos below $10^{13.5}\MS$, among which halos above $10^{12}\MS$ contribute most.
Clusters above $10^{13.5}\MS$ produce the high-DM tail above the $90$th percentile.
In the following, we first demonstrate this picture and then use it to explain the differences between the three simulations.

In the upper panel of Figure~\ref{fig:7_DMfraction_halomass}, we split the DM in each percentile of the TNG distribution according to the mass of the halos that produced it.
We find that the higher the percentile, the larger the halo mass that dominates it.
This is expected, as only the most massive halos are capable of producing the very high DM outliers.
Halos above $10^{14}\MS$ are rich in electrons but rare, so that they imprint on the distribution only above the $95$th percentile and dominate it above the $98$th percentile.
Halos between $10^{13}$ and $10^{14}\MS$ mark the transition between the core and the tail.
In the following, we adopt $10^{13.5}\MS$ as the dividing mass.
Below the $90$th percentile, the signal is shared between the IGM and the halos with masses smaller than $10^{13.5}\MS$.

The lower panel of Figure~\ref{fig:7_DMfraction_halomass} bolsters this result.
The fraction of sightlines that cross a halo above $10^{14}\MS$ rises steeply above the $90$th percentile and exceeds one half at the $98$th percentile, while halos between $10^{13}$ and $10^{14}\MS$ are crossed most often between the $80$th and $98$th percentiles.
We note that the halo mass function of TNG is not complete beyond $10^{15}\MS$.

A direct test of the findings above is shown in the lower panel of Figure~\ref{fig:5_pdf_z05}, where we remove the contribution of all halos above $10^{14}\MS$ within $r_{200}$ from TNG.
The core remains largely unchanged, while the extended high-DM tail almost disappears.
We also display two fitting functions to the full distribution in this figure, which we describe in detail in Sections~\ref{subsubsec:model_pdf_shape} and \ref{subsubsec:indirect_literature}.

Figure~\ref{fig:8_std_contribution_halos_mass} brings us back to the variance by quantifying how much each mass range contributes to it.
We show the share of the variance of $\mathrm{DM_{cos}}$ in TNG at $z=0.5$ that is carried by the IGM and by halos in different mass bins.
As in Figure~\ref{fig:6_norm_moments_rhocrit}, the share of a component is the covariance of its DM with the total $\mathrm{DM_{cos}}$, divided by the total variance.
We find that the largest contribution to the variance comes from halos with masses of $10^{14}$ to $10^{15}\MS$, which carry $36$ to $42\%$, although these clusters affect only the highest five percent of sightlines.
Halos between $10^{13}$ and $10^{14}\MS$ contribute the second largest share of $17$ to $25\%$.
All halos below $10^{13}\MS$ together account for only $12$ to $21\%$.
In line with the dividing mass adopted above, we conclude that the variance is mainly sensitive to halos above around $10^{13.5}\MS$.

This picture allows us to explain the shapes of the PDFs in the upper panel of Figure~\ref{fig:5_pdf_z05}, which we discussed in the previous section.
Two effects dictate the shape: the underlying baryonic feedback and the box size of the simulation.
In TNG, with its moderate feedback, the halos hold a large fraction of their baryons.
We therefore see a pronounced power-law tail towards high DM, which results from the inner gas profiles of the halos, projected onto the sky and weighted by the halo mass function.

In Illustris, halos between $10^{13}$ and $10^{14}\MS$ are mostly evacuated (see Figure~\ref{fig:2_fgas_M200}), which leads to the steep decline of the PDF at high DM.
In principle, we would expect halos above $10^{14}\MS$, whose gravitational potential is deep enough to retain their gas against the feedback, to produce a plateau at the high-DM end.
However, in the rather small box of $75\,\Mpch$, these halos are too rare to produce this effect.

For Simba, the feedback acts most strongly on halos between $10^{12}$ and $10^{13}\MS$, below the mass range that is evacuated in Illustris.
Together with Simba's larger box, this leaves enough massive halos that hold their electrons, so that the PDF exhibits a long tail at the high-DM end.
Over the range from $10^{12}$ to $10^{13.5}\MS$, however, the cumulative effect of feedback is approximately the same in Simba and Illustris.
Illustris retains more electrons in the lower part of this range and Simba in the upper part, with a transition mass that increases from about $10^{12.5}\MS$ at $z=0$ to about $10^{13}\MS$ at $z=0.5$ and $1.0$ (see Figure~\ref{fig:2_fgas_M200}).
This explains the very similar core widths of the two simulations and their differences in terms of the variance in Figure~\ref{fig:4_std_IGM_comp}. 

These results have a direct consequence for the interpretation of observations.
Since clusters imprint only on the high-DM tail, constraining feedback on the cluster scale requires an accurate model of this tail.
Forcing the observations into an analytical PDF that does not capture the tail, such as a lognormal (lower panel of Figure~\ref{fig:5_pdf_z05}), would bias the inferred feedback on the cluster scale.

With the current sample of about $100$ FRBs, we cannot probe the highest $5$ percent of the DM distribution, i.e., the tail of the PDF.
This regime would be necessary to constrain the baryon content of clusters with masses $\gtrsim 10^{14} \MS$.
The mass range that we can examine with the cosmic DM distribution lies between $10^{12}$ and $10^{13.5} \MS$. 
We return to this point in Sections~\ref{subsubsec:model_pdf_shape} and \ref{sec:comparison}.

\subsection{Dominant Contribution Across Redshift}\label{subsec:dominant_contribution}

The halos that shape the cosmic web signal cover a different mass range than the halos probed by the host contribution.
FRB hosts are dominated by halos of $10^{11}$--$10^{12.5}\,\MS$ when tracing a young stellar component like magnetars, and extend to higher masses when probing an older stellar component, reaching $10^{11}$--$10^{14}\,\MS$ (see Section \ref{subsec:rt_hosthalos}).
\citet{Konietzka_2026a} showed that for the FRB host the ordering according to the physical model goes from TNG via Illustris to Simba, with TNG leading to the highest and Simba to the lowest host measurement.
In contrast, in this work we see that the effect of the Simba model seems to lie in between TNG and Illustris (for the standard deviation), so the ordering of Illustris and Simba is reversed.

We explain this by the difference in mass range that each contribution, host versus cosmic DM, probes.
Above a mass that increases from about $10^{12.5}\MS$ at $z=0$ to about $10^{13}\MS$ at $z=0.5$ and $1.0$, Simba retains more electrons in its halos than Illustris, which raises the variance of the cosmic contribution (see Figure~\ref{fig:2_fgas_M200}).
Below this mass, which includes the regime the hosts sample, Illustris retains more electrons over most of the mass range, and Simba is the model with the stronger feedback.
Combining both effects, Illustris and Simba appear to be interchanged depending on whether we probe the host or the cosmic web.

Since the two DM components are sensitive to different halo masses, we next determine at which redshifts each component dominates the DM signal, and hence which halo masses the FRBs probe at a given redshift.
We find that the difference in the variance between the TNG and Illustris models is dominated by the host at redshifts below around $z\approx0.3$.
At redshifts beyond $z\approx0.3$ the cosmic web takes over.

This implies that a low-redshift FRB sample mainly probes the halos that host the FRBs, rather than the halos intersected along the line of sight.
The mass range of these host halos depends on the FRB source mechanism.
At high redshift, in contrast, the cosmic web dominates, and FRBs probe the halos along the line of sight.
In this regime, the core of the cosmic DM distribution, probed by the percentile width, is shaped by the gas content of halos with masses between $10^{12}$ and $10^{13.5}\MS$.
The variance is mainly sensitive to halos above about $10^{13.5}\MS$ (Figure~\ref{fig:8_std_contribution_halos_mass}).
Probing these halos, however, requires detailed modeling of the highest $5\%$ of sightlines (Section~\ref{subsec:foreground_halos}).

\section{A Complete Model for the DM Distribution Function}\label{sec:DMmodel}

One way of comparing the simulated dispersion measures with observations, is to fit an analytical PDF to the observed DM--z relation and to compare the best fit parameters of this fit with the simulations.
We refer to this kind of comparison as the indirect method (see Section \ref{sec:comparison}).
In this section, we introduce a complete analytical model to describe the DM PDF.
First, we explain how one can parameterize the host DM in Section \ref{subsec:hostmodel}. 
Second, in Section \ref{subsec:cosmicmodel}, we motivate the model we implement for the cosmic DM contribution.  

We note here that in Section \ref{sec:comparison} we will also introduce a different and more direct way of comparing observations to simulations.
This so called direct method is in principle unaffected by the approximations made in the following sections about the analytic model.

\subsection{Modeling the Host DM}\label{subsec:hostmodel}

As shown in \citet{Konietzka_2026a}, a lognormal PDF provides a good description of the host DM contribution.
Its two free parameters follow from two properties of the underlying data: the median and the half-width between the $16$th and $84$th percentiles.
Both of these quantities evolve with redshift according to a broken power law, where the underlying physical model sets the position of the break and the shape of the evolution.

For the currently observed FRB sample, a broken power law, which comes with at least $6$ free parameters, is too complex when the host is analyzed together with the cosmic web.
For this combined analysis, we find that a single power law with either a free or a fixed index is sufficient to describe the few data points, most of which lie at redshifts below $1.0$.
Once upcoming surveys have increased the total number of localized FRBs and extended the observed redshift range, the broken power law model should be used instead.

\subsection{Modeling the Cosmic DM}\label{subsec:cosmicmodel}

\subsubsection{The Evolution of the Mean and Variance}\label{subsubsec:model_evl_mean_var}

Here we describe an analytic model for the cosmic DM contribution.
The mean evolution of the cosmic DM is determined by the ratio of dispersive electrons to the total number of baryons, $f_{eb}(z)$, $\Omega_b$, and the Hubble parameter $H(z) = H_0\,\sqrt{\Omega_\Lambda+\Omega_m\,(1+z)^3}$ \citep[see also][]{Ioka_2003, Konietzka_2025}, leading to
\begin{equation}\label{eq:meanDMcosmic}
\left<\mathrm{DM}\right>(z) = \mathcal{A} \int_0^z \, \frac{(1+z)\, \Omega_b \, H_0 \, f_{eb}(z)} {\sqrt{\Omega_\Lambda + \Omega_m (1+z)^3}}\,dz,
\end{equation}
where the prefactor $\mathcal{A} = 3\,c\,(8\,\pi\,G\,m_p)^{-1}$ combines the speed of light $c$, the gravitational constant $G$, and the proton mass $m_p$.

The variance of the observed signal is directly related to the electron-electron power spectrum, $P_{ee}(k,z)$.
Following \citet{McQuinn_2014} and \citet{Takahashi_2021} we find
\begin{equation}\label{eq:varDMcosmic}
  \sigma_{\mathrm{DM}}^{2}(z) \approx \int_{0}^{z}\frac{c\,\mathrm{d}z}{H(z)}\,W^{2}(z) \int_{0}^{\infty}\frac{\mathrm{d}k}{2\pi}\;k\,P_{ee}(k, z) ,
\end{equation}
with the kernel defined as
\begin{equation}\label{eq:kernel_varDMcosmic}
  W(z) = \frac{3\,H_0^2\,\Omega_b}{8\,\pi\,G\,m_p}\,f_{eb}(z)\,(1+z).
\end{equation}

While the mean is straightforward to calculate, it has proven difficult to find an expression for the variance as a function of redshift that is both accurate and simple across physical models.
One approach to tackle this is to directly model the power spectrum $P_{ee}(k, z)$, and then to solve the integral defined in Equation (\ref{eq:varDMcosmic}).
However, this comes with a large number of free parameters that describe and affect the power spectrum in different ways, as implemented for example in the baryonification model \citep{Schneider_2019}, while being degenerate in the one-dimensional DM variance.
Alternatively, when limiting to a single free parameter to model $P_{ee}(k, z)$ as done in \citet{Reischke_2025}, it is unclear whether the model in $P_{ee}(k, z)$ is flexible enough to describe the evolution of the variance correctly across physical models.

\begin{figure*}[]
    \centering
    \includegraphics[width=1.0\textwidth]{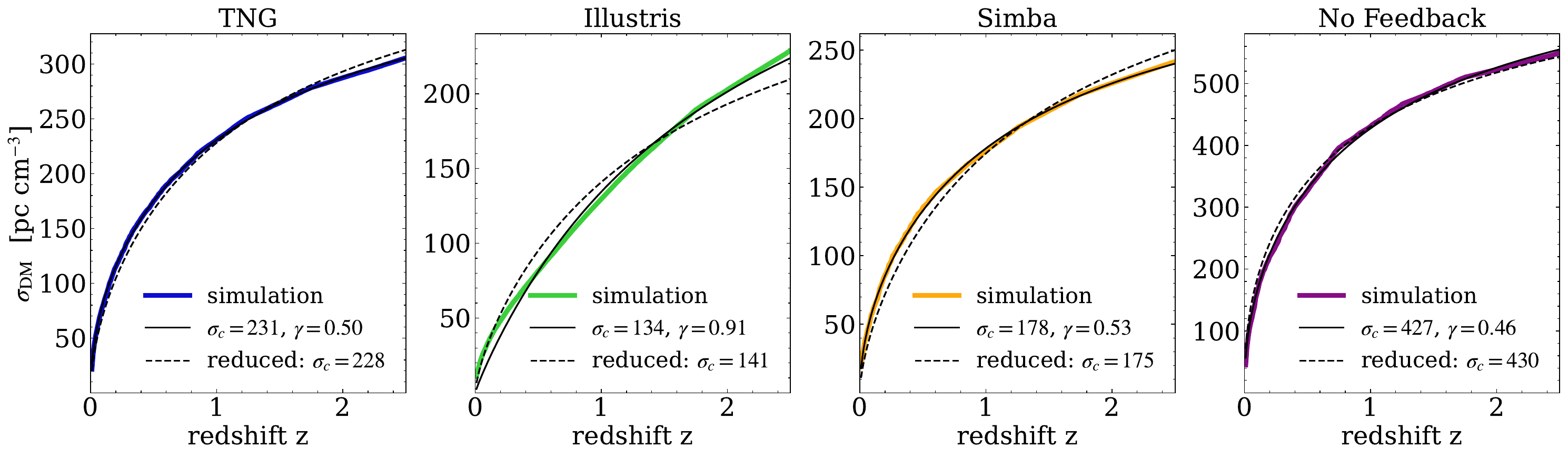}
   \caption{\textbf{Modeling the evolution of cosmic DM with redshift.}
   From left to right we show the standard deviation $\sigma_\mathrm{DM}$ of the cosmic DM as a function of redshift for TNG (blue), Illustris (green), Simba (orange) and for electrons that perfectly trace the dark matter (purple).
   Black solid lines show the two-parameter model of equation~(\ref{eq:var_newmodel}) with $\sigma_c$ and $\gamma$ as free parameters.
   The black dashed lines show the reduced one-parameter model, in which $\gamma$ is defined as a power law in $\sigma_c$.
   \label{fig:9_var_model}}
\end{figure*}

\cite{Macquart_2020} proposed to model the evolution of the variance directly with a single free parameter, called the F-parameter, intended to characterize the strength of the underlying baryonic feedback, which we refer to here as $\sigma_F$.
Based on \cite{Miralda_2000_NormalFit}, \cite{Macquart_2020} define a normal-power distribution function with shape parameters\footnote{Note that \cite{Macquart_2020} use shape parameters \mbox{$\alpha = 3$} and \mbox{$\beta = 3$}. This implies that the variance in their model is only well-defined when the PDF is truncated at high DM values, such that the moment-integral is guaranteed to converge. We note that setting $\beta > 3$ or assuming $\beta=3$ and cutting off the PDF at high DM leads to the same qualitative results described here, such that for the remainder of this section we assume $\beta > 3$.} $\alpha$ and $\beta$ to describe the DM distribution function across redshift \citep[see also][]{Konietzka_2025}.

For this model with a constant F-parameter ($\sigma_F$), it is often assumed in the literature that for small redshifts $\sigma_{\mathrm{DM}}(z)\,\langle\mathrm{DM}\rangle^{-1}(z) \sim z^{-1/2}$, where we denote the mean DM as $\langle\mathrm{DM}\rangle(z)$ and the DM variance\footnote{\cite{Macquart_2020} denote $\sigma_{\mathrm{DM}}$ as a shape parameter in their PDF. In contrast, in this work, $\sigma_{\mathrm{DM}}$ stands for the true standard deviation.} as $\sigma^2_{\mathrm{DM}}(z)$. 
In contrast, when we calculate the second moment integral of the \cite{Macquart_2020} PDF, we find for the variance the following expression as a function of redshift: 
\begin{equation}\label{eq:var_Macquart}
\sigma_{\mathrm{DM}}^{2}(z) = \langle \mathrm{DM} \rangle(z)^2 \left( \frac{G_0(y(z))\, G_2(y(z))}{G_1(y(z))^2} - 1 \right),
\end{equation}
where the functions $G_n(y)$ are defined as $G_n(y) = \Gamma(\delta_n)\, D_{-\delta_n}(-y)$ with the gamma function $\Gamma(\cdot)$, the parabolic cylinder function $D_{\cdot}(\cdot)$, and $\delta_n = \alpha^{-1}\,(\beta - 1 - n)$ for $n = 0, 1, 2$.
The parameter $y(z)$ is obtained by solving the following expression\footnote{Equation (\ref{eq:Gfactors_var_Macquart}) follows from the condition $\langle\mathrm{DM}\,\langle\mathrm{DM}\rangle^{-1}\rangle = 1$.
This condition fixes the parameter $C_0$ introduced in \cite{Macquart_2020} at each redshift.
Our variable $y$ is a rescaled version of $C_0$. We find $y = (\alpha\,\sigma_F)^{-1}\,C_0\,\sqrt{z}$.} for each $z$:
\begin{equation}\label{eq:Gfactors_var_Macquart}
\frac{G_1(y)}{G_0(y)} = \left(\frac{\alpha\,\sigma_F}{\sqrt{z}}\right)^{1/\alpha}.
\end{equation}
The parabolic cylinder function $D_{\cdot}(\cdot)$ is defined as:
\begin{equation}\label{eq:Dpara}
    D_{\nu}(x) = \frac{e^{-\frac{x^2}{4}}}{\Gamma(-\nu)} 
\int_0^\infty e^{- \frac{t^2}{2} - xt}\, t^{-\nu-1}\, dt.
\end{equation}

In the limit of $z\ll 1$, we find from equation (\ref{eq:var_Macquart}):
\begin{equation}
\sigma_{\mathrm{DM}}(z)\,\langle \mathrm{DM} \rangle ^{-1}(z) \approx \sqrt{\frac{\Gamma(\delta_0)\,\Gamma(\delta_2)}{\Gamma(\delta_1)^2} - 1 },
\end{equation}
and for $z \gg 1$ we derive: 
\begin{equation}
\sigma_{\mathrm{DM}}(z)\,\langle \mathrm{DM} \rangle ^{-1}(z) \approx \, \frac{\sigma_F}{\sqrt{z}}.
\end{equation}
This implies that, contrary to the literature, the scaling of $\sim z^{-1/2}$ is only obtained for large values of $z$.
The confusion here arises from the fact that the shape parameter in the PDF from \citet{Macquart_2020} scales as $\sigma_F\,z^{-1/2}$.
However, as we see from the equations above, the true relative standard deviation of the PDF is only equal to this shape parameter at very high redshifts.
At low redshifts the relative standard deviation converges to a constant.
This reflects that the PDF from \citet{Macquart_2020} converges to a limiting form that does not depend on $\sigma_F$, implying that the shape of the distribution function becomes independent of the feedback strength.

Furthermore, \citet{Konietzka_2025} showed that the PDF underlying the calculations above does not match the functional form of simulated dispersion measures.
We therefore conclude that $\sigma_F$ should not be interpreted as a variance parameter, and that modeling the DM variance through $\sigma_F$ should be avoided.

In this work, we introduce the following simple two-parameter model with free parameters $\sigma_c$ and $\gamma$, which is able to correctly encapsulate the variance evolution with redshift across all physical models considered here:
\begin{equation}\label{eq:var_newmodel}
\sigma_{\mathrm{DM}}^2(z) = \sigma^2_c \, \left(\frac{\chi(z)}{\chi(1)}\right)^{2\gamma},
\end{equation}
where $\chi(z)$ is the comoving distance at redshift $z$.

One way to motivate this approach is to go back to Equation (\ref{eq:varDMcosmic}).
Assuming a matter dominated Universe and that $P_{ee}(k, z)$ perfectly traces the total matter distribution leads to $P_{ee}(k, z) = F(k)\,(1+z)^{-2}$ in the linear regime with some $k$-dependent function $F(k)$.
Inserting this expression for the electron power spectrum into Equation (\ref{eq:varDMcosmic}) gives $\sigma_{\mathrm{DM}}(z) \sim \chi(z)^\gamma$, with $\gamma=0.5$.
The exponent of $\gamma=0.5$ is also obtained by stacking different halo contributions along the line of sight \citep{Zhuge_2026}.
However, we find that a fixed $\gamma=0.5$ is not flexible enough to account for the variance evolution across physical models.
In order to account for the cosmological constant, the non-linear evolution of the Universe and the details of feedback, we allow $\gamma$ to be free.

We show the model fitted to the standard deviation of TNG, Illustris and Simba in Figure~\ref{fig:9_var_model} in the colors blue, green, and orange, respectively.
We also show the variance in the case of the electrons perfectly tracing dark matter across all spatial scales in purple.
In all four cases we find excellent agreement between our model and the simulations, across the redshifts from $0$ to $2.5$.

Furthermore, we find that the slope $\gamma$ can be well described by a declining power law in $\sigma_c$, reducing the model from a two- to a one-parameter model:
\begin{equation}
\gamma(\sigma_c) = \left(\frac{\gamma_0}{\sigma_c}\right)^{\gamma_1},
\end{equation}
with $\gamma_0 \approx 70\DM$ and $\gamma_1 \approx 0.5$.
We show this reduced model with dashed lines in Figure \ref{fig:9_var_model}.

\subsubsection{The PDF Shape at a Fixed Redshift}\label{subsubsec:model_pdf_shape}

We model the higher moments beyond the variance by choosing a fixed distribution function at a given redshift, implying that we express all moments of order $3$ or higher as a function of the mean and the variance\footnote{Note that for a PDF with a power-law tail $\propto x^{-\beta}$, the moments of order $n \geq \beta - 1$ diverge. In this case the statement should be understood as a closure relation: the mean and the variance alone determine the full shape of the PDF.}.
This limitation to two free parameters is currently necessary due to the small FRB sample size.
However, it will be crucial to extend this description to a more flexible model with larger samples.

As we have seen in Section~\ref{subsec:foreground_halos}, to probe halo masses beyond $10^{13.5}\MS$, we have to carefully model the high DM tail.
A lognormal PDF, however, rises too slowly on the low DM end and declines too rapidly at the high DM end.
\citet{Konietzka_2025} therefore proposed to use a modified-normal distribution function, which has the free parameters $\mu$ and $\sigma$ and a power-law decline at high DM:
\begin{equation}\label{eq:pdf_np}
    p(x\,|\, \mu, \sigma) = C\exp\left(-\frac{\mu^2\left(x^{-\alpha}\mu^\alpha - 1\right)^2}{2\,\sigma^2\,\alpha^2}\right)\left(\frac{\mu}{x}\right)^{\beta},
\end{equation}
with shape parameters $\alpha=1$ and $\beta=3.3$, and normalization $C$. 

The mapping from the mean and variance to the free parameters $\mu$ and $\sigma$ is not trivial.
For $\alpha=1$, we find a closed-form solution for $\sigma$:
\begin{equation}
\sigma^2(\mu) = \left(1 - \frac{\langle x\rangle}{\mu}\right) \frac{\mu^4}{\langle x^2\rangle\,(\delta - 1)},
\end{equation}
where we define $\delta = \beta - 2$.
Based on that, obtaining $\mu$ corresponds to finding the root of the following function~$f(\mu)$:
\begin{equation}\label{eq:pdf_np_func_f}
f(\mu) = D_{-\delta-1}\!\left(\frac{-\mu}{\sigma(\mu)}\right)\,\frac{\langle x \rangle\, \sigma(\mu)\,\delta}{\mu^2}- D_{-\delta}\!\left(\frac{-\mu}{\sigma(\mu)}\right),
\end{equation}
with the parabolic cylinder function $D_{\cdot}(\cdot)$ defined in equation (\ref{eq:Dpara}).

However, there are two limitations of this PDF.
First, the PDF has no closed-form cumulative distribution function.
Second, for fixed exponents, its relative width, \mbox{$\sigma_{\rm DM}/\langle {\rm DM} \rangle$}, is bounded, where the maximum is reached for $\sigma$ going to infinity.
Since the scatter of ${\rm DM}_{\rm cos}$ grows more slowly with distance than its mean, the relative width increases towards low redshift, and some of the simulated distributions exceed this bound at $z \lesssim 0.04$.

Therefore, we decided to implement the following distribution function, called exp-pow distribution, instead. 
Its relative width is not bounded, and its shape is otherwise very similar to that of the modified normal PDF. 
It also provides an excellent fit to numerical simulations \citep[see][]{Konietzka_2025}.
Defined with the parameters $\mu>0$ and $\beta>3$ as well as  normalization $C$, the PDF can be written as: 
\begin{equation}\label{eq:pdf_ep}
    p(x\,|\, \mu, \beta) = C \, \exp\left(-\left(\frac{\mu}{x}\right)^3\right)\,\left(\frac{\mu}{x}\right)^\beta.
\end{equation}

Introducing the function $\epsilon(\beta, m) = \Gamma\!\left(\frac{\beta-m}{3}\right)$, the free parameter $\mu$ is directly proportional to the mean:
\begin{equation}
\mu = \langle x\rangle\, \frac{\epsilon(\beta, 1)}{\epsilon(\beta, 2)}. 
\end{equation}
To obtain $\beta$, we have to find the root of the following function $f(\beta)$:
\begin{equation}
f(\beta) = \frac{\epsilon(\beta, 1)\, \epsilon(\beta, 3)}{\epsilon(\beta, 2)^2} - \frac{\langle x^2 \rangle}{\langle x\rangle^2}.
\end{equation}

By convolving the cosmic distribution function defined in Equation (\ref{eq:pdf_ep}), which is informed by the moment evolution from equations (\ref{eq:meanDMcosmic}) and (\ref{eq:var_newmodel}), with the lognormal host distribution we obtain the complete extragalactic DM PDF. 
We will refer to fitting this distribution function to the observed FRBs as the indirect method.

\begin{figure*}[]
    \centering
    \includegraphics[width=1.0\textwidth]{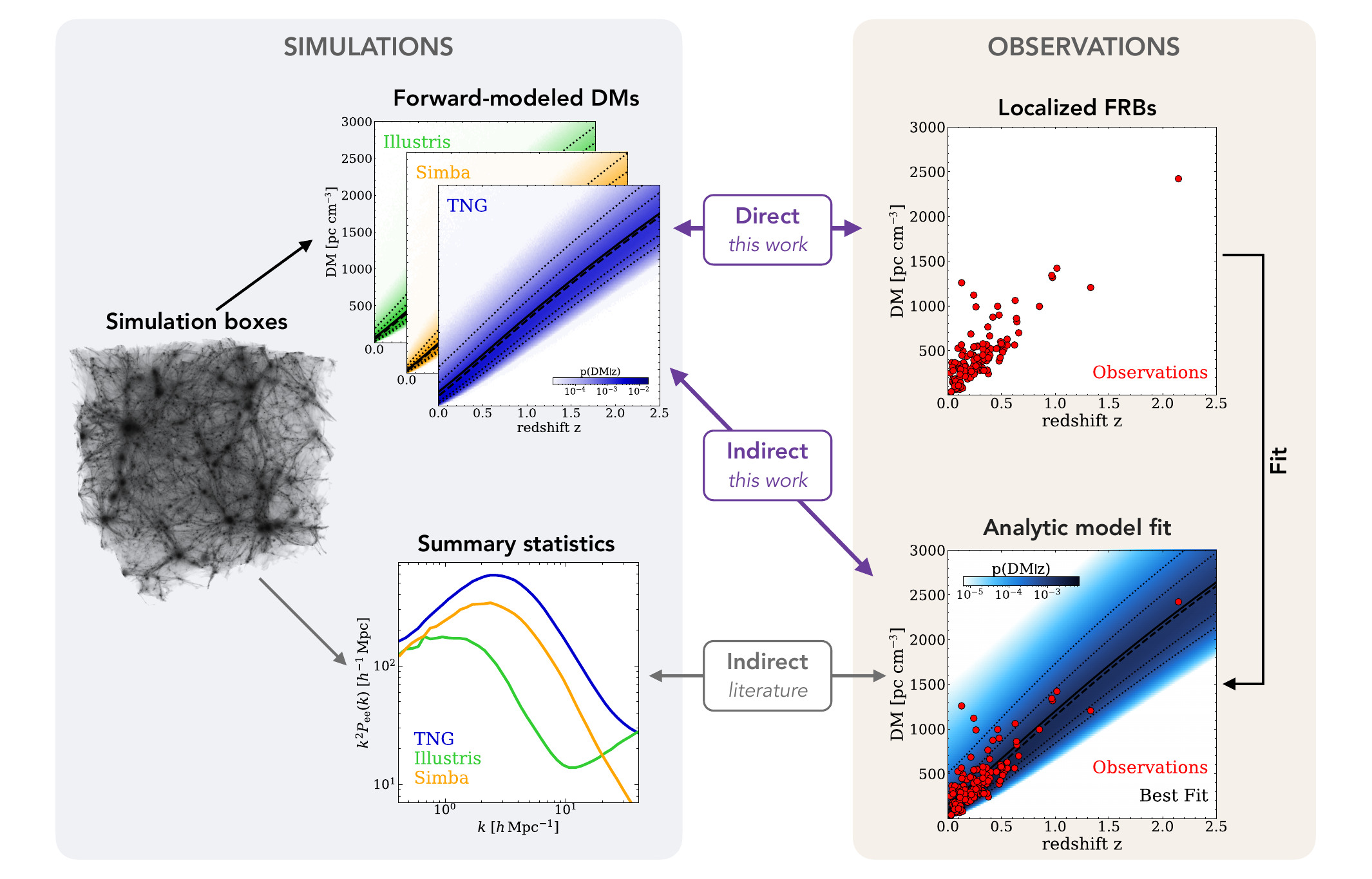}
    \caption{\textbf{Schematic overview of the comparison between simulations and observations.}
    We show the different ways in which we compare simulations and FRB observations.
    \textbf{Left side:} We show the quantities derived from the simulations.
    From the simulation boxes we forward-model the DM distribution $p(\mathrm{DM}|z)$ for TNG in blue, Simba in orange, and Illustris in green.
    Alternatively, the simulations can be reduced to summary statistics such as the electron-electron power spectrum.
    \textbf{Right side:} We show the quantities derived from the observations.
    The localized FRBs are displayed in red.
    An analytic model for $p(\mathrm{DM}|z)$ is fitted to the data in the lower right panel.
    Single arrows mark quantities that are derived from one another.
    Double arrows mark the comparisons between simulations and observations.
    In the direct approach we compare the forward-modeled DMs with the observed DMs, without assuming a functional form.
    In the indirect approach we compare the forward-modeled DMs with the best-fit analytic model in the DM--redshift space.
    The two comparisons applied in this work are displayed in purple.
    The grey arrows correspond to the indirect approach of the literature, in which the best-fit model is compared with summary statistics of the simulations \citep{Reischke_2025, Sharma_2026}.
    \label{fig:10_overview_approaches}}
\end{figure*}

\section{Constraining Baryonic Feedback}\label{sec:comparison}

With the simulated data and models in hand, there are two ways to test baryonic feedback with FRBs: a direct approach and an indirect approach.
We illustrate both approaches schematically in Figure \ref{fig:10_overview_approaches}.

In the direct approach, we forward-model FRB DMs through numerical simulations, to compare the simulated sample with the observed one.
In this case, both the host and the cosmic web distribution functions are inferred from the simulations.
Only the ISM and halo contributions of the Milky Way are approximated with existing models.
This approach allows us to make a like-for-like comparison between simulations and observations.

In the indirect approach, we construct an analytic distribution function that describes the combined contribution of the host and the cosmic web to the observed DM.
The PDF developed in Section \ref{sec:DMmodel} serves exactly this purpose.
This PDF is then fitted to the observational data, yielding best-fit parameters that can be compared with simulations.
The indirect approach has been applied before \citep[e.g.,][]{Reischke_2025, Sharma_2026}, but previous studies and this work differ in the simulated quantity against which the best-fit parameters are compared.
Previous works compare the best-fit parameters with a summary statistic of the simulations, such as the power spectrum.
This requires a translation between the DM distribution and this summary statistic, which leaves room for additional systematic uncertainties (see Section~\ref{subsubsec:indirect_literature}). 
In this work, we instead compare the best-fit parameters with the same parameters measured from our forward-modeled DM maps.
Our comparison therefore takes place directly in the DM--redshift space, in which the FRBs are observed.

In the following, we apply both approaches, direct and indirect, to the FRB data to test for baryonic feedback. 
We also discuss the benefits and shortcomings of each approach.

\subsection{The Milky Way Disk \& Halo}\label{subsec:mw}

Before we compare simulations and observations, we describe two ingredients on the observational side: the Milky Way foreground (this section) and the FRB sample (Section \ref{subsec:obs}).
The Milky Way's DM contribution has to be subtracted from every burst to obtain the extragalactic DM.
This contribution consists of the MW halo and the star-forming Galactic disk \citep{Foley_2023, Konietzka_2024}. 

The free electrons in the Galactic disk are well constrained by observations of nearby pulsars.
Informed by these constraints, we use the disk model by \citet{Ocker_2026}, which revises the earlier Galactic model of \citet{Cordes_2002, Cordes_2003}.

The halo, on the other hand, is far less well constrained.
Recent observations and models point to a mean value between $10$ and $70\,\DM$, with a scatter of a few tens up to several hundred $\DM$ \citep{Prochaska_Zheng_2019, YT_2020, Keating_2020, Das_2021, Cook_2023}.
Given this uncertainty, we adopt three halo models in this work.

The first model assigns the same DM value to every direction on the sky.
We vary this value between $0$ and $70\,\DM$.
The second model by \citet{YT_2020} is based on diffuse X-ray emission observations of the hot halo gas.
Depending on the direction, its DM ranges from about $30$ to $245\,\DM$, with a mean of roughly $43\,\DM$.
The third model, recently developed by \citet{Lucchini_2026}, is based on ENGAWA \citep{Lucchini_2026_b}, a suite of simulations that focus their resolution on four Milky Way analogs, with extra refinement in the circumgalactic medium.
Its predicted DM varies across the sky from below $10\,\DM$ to above $100\,\DM$ and averages to roughly $40\,\DM$, slightly below the model of \citet{YT_2020}.

Throughout our analysis, we use the model by \citet{Lucchini_2026} as our default. 
We explore the effect of switching to one of the other approaches in Sections~\ref{subsubsec:direct_limitations} and \ref{subsubsec:indirect_limitations}.

\begin{figure*}[]
    \centering
    \includegraphics[width=0.85\textwidth]{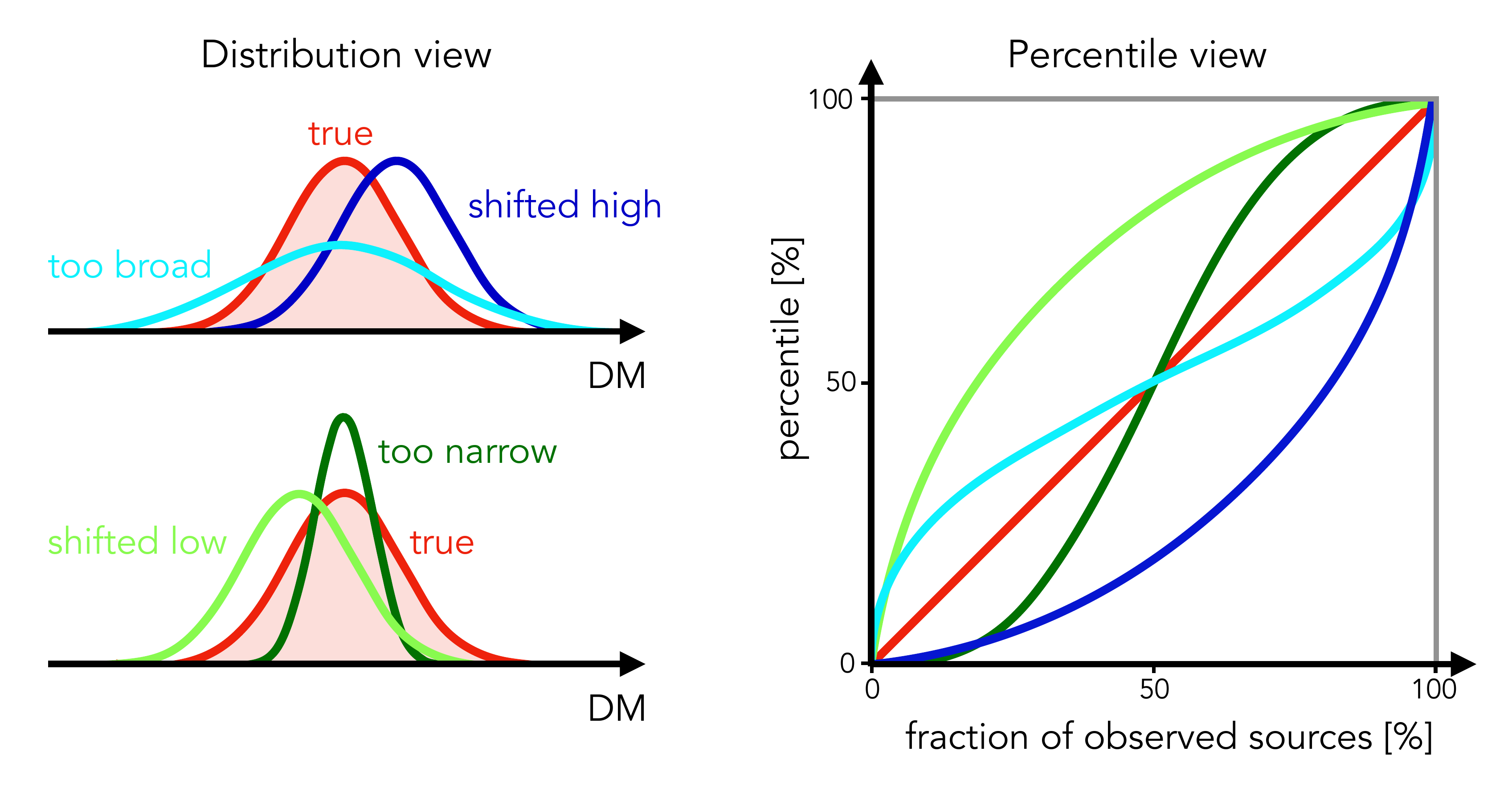}
    \caption{\textbf{A schematic overview of the direct approach.}
    We show schematically how an offset in the mean and a difference in the width between simulated and observed DMs change the shape of the percentile curve within the direct approach.
    A lower or higher mean corresponds to an upward or downward shift in the percentile plot.
    A wider or narrower distribution corresponds to an S-shaped curve.}
    \label{fig:11_schematic_overview}
\end{figure*}

\newpage

\subsection{Observational FRB Sample}\label{subsec:obs}

In order to constrain baryonic feedback, we confront the simulations with the catalog of localized FRBs compiled in \citet{Konietzka_2026a}.
The catalog contains $161$ FRBs with redshifts up to $2.15$ and observed DMs between about $90$ and $2500\,\DM$.
Most sources are located at a redshift of around $0.3$.

From this catalog, we build our final sample with the following selection criteria.
A burst is kept only if its observed DM exceeds the combined disk and halo DM of our Milky Way model (Section~\ref{subsec:mw}).
Bursts closer to the Galactic plane than $|b| = 10^\circ$ or nearer than $z = 0.02$ are discarded, since the Galactic foreground forms a large part of their measured DM, and errors in the Milky Way model could bias the inferred extragalactic DM.
We require a spectroscopic host redshift, and reject hosts whose identification relied on a maximum redshift inferred from the observed DM. 
Finally, the host assignment must be secure: we require $P_{\rm host} \geq 0.8$ and drop bursts for which the localization paper only gives the most likely host.
After these cuts, $N_{\rm obs} = 128$ FRBs remain.

We also test how sensitive our results are to the selection criteria described above.
Our conclusions remain unchanged when we vary the minimum redshift between $0$ and $0.05$, when we lower the latitude cut to $|b| = 5^\circ$, and when we remove it entirely.
Likewise, our conclusions do not depend on whether we include or exclude the three FRBs at $z < 0.3$ with $\mathrm{DM} \gtrsim 900\,\DM$, which likely have an unusually large host contribution.

\begin{figure*}[]
    \centering
    \includegraphics[width=1.0\textwidth]{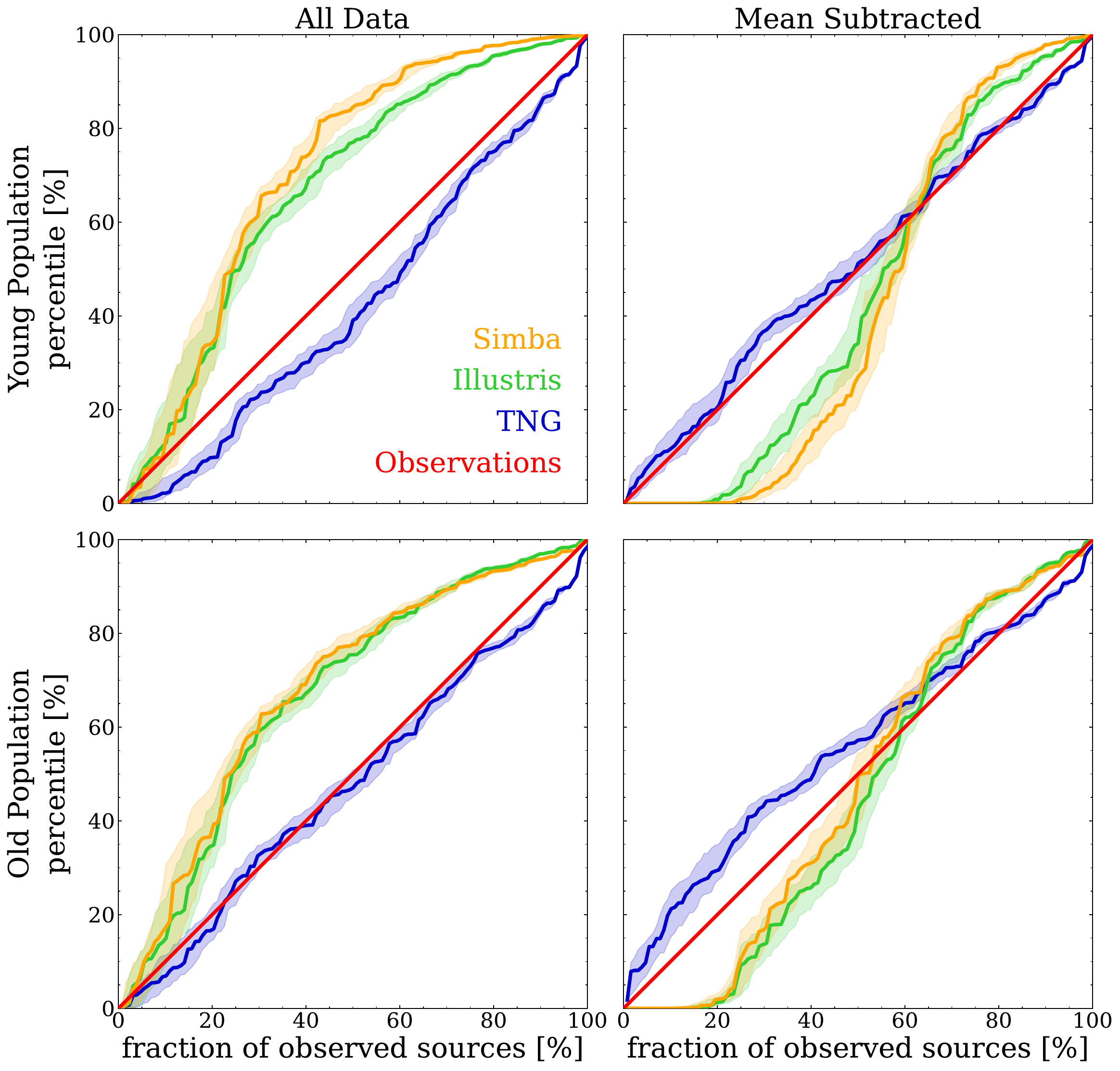}
    \caption{\textbf{Probing baryonic feedback with the direct approach.}
    For each observed burst, we determine the percentile at which its extragalactic dispersion measure falls within the simulated DM distribution at the same redshift. Here we show the sorted percentiles against the cumulative fraction of sources.
    A perfectly calibrated model would follow the red diagonal line.
    A curve above the diagonal implies that the simulation underpredicts the observed DM, and a curve below the diagonal implies the opposite. 
    An S-shaped curve indicates a mismatch in the width of the distribution.
    We present the results for TNG in blue, Illustris in green, and Simba in orange.
    The shaded bands correspond to an uncertainty of $\pm20\%$ on the Milky Way foreground.
    The top row is based on a young FRB population, whereas the bottom row corresponds to old progenitors.
    The left column compares the entire extragalactic DM distribution with the simulated distribution, so both the mean and width of the distribution enter into the picture.
    In the right column, the mean has been removed from the data and each simulation.
    This isolates the width (and higher-order moments) of the distribution as the remaining distinctive feature.}
    \label{fig:12_DM_percentile}
\end{figure*}

\subsection{Direct Approach}\label{subsec:direct}

In this section, we describe our direct comparison between the forward-modeled simulations and the observed FRB data.
We first present the method and our measurement in Section~\ref{subsubsec:direct_measurement}.
Following that, we discuss the limitations of this comparison in Section~\ref{subsubsec:direct_limitations}.

\subsubsection{Measurement}\label{subsubsec:direct_measurement}

We compare our forward-modeled FRBs directly to the observational data in the bottom panels of Figure~\ref{fig:1_direct_overview}.
The simulations TNG, Illustris and Simba are displayed in blue, green and orange, respectively. 
The observed data points are shown in red.
We infer two conclusions from Figure \ref{fig:1_direct_overview}.
First, the overall mean DM of TNG lies above the one from Simba and Illustris.
This is mainly driven by the higher median host DM values in TNG compared to the other two simulations.
The differences between the cosmologies and dispersive electron fractions of the simulations add an additional effect.
Second, the distribution function in TNG seems to be overall too wide, while the PDFs of Simba and Illustris are too narrow to explain the data correctly.

\newpage

To move beyond this qualitative, by-eye statement, we next infer for each observed source $i$ the percentile $q_i$, defined as
\begin{equation}\label{eq:percentile}
q_i = \int_0^{\mathrm{DM}_i}p_{s_j}(x|z_i)\,dx,
\end{equation}
given the simulation $s_j$ and its extragalactic DM distribution $p_{s_j}(x|z_i)$ at redshift $z_i$.
Assuming all FRBs are independent of each other, we expect the percentiles $q_i$ to be distributed uniformly between $0$ and $1$ if a simulation describes the data correctly.
Furthermore, if we sort all sources by their $q_i$ and plot the percentiles against the fraction of observed sources, we obtain a one-to-one correspondence, that is, a diagonal line.

This is illustrated schematically in Figure~\ref{fig:11_schematic_overview}.
We demonstrate how a shift and a difference in the width of the simulation data, relative to the underlying observed data, impact the percentile view of the direct approach.
A lower or higher mean corresponds to an upward or downward shift of the simulated curve, respectively.
Increasing or decreasing the distribution width leads to an S-shaped distortion of the curve.

We quantify the agreement between simulations and observations with two statistics, the Kolmogorov-Smirnov (KS) and the Anderson-Darling \citep[AD,][]{AndersonDarling_1952} statistic.
In our context, the KS statistic is the largest vertical distance between a simulated curve in Figure~\ref{fig:12_DM_percentile} and the red diagonal.
The AD statistic integrates the squared vertical distance over the whole curve, with a weight that increases towards both ends, such that it gives more emphasis to the tails of the distribution function.

We calibrate both statistics with forward-modeled mock catalogs.
For each simulation and each population we generate $N_{\rm mock}=10^{6}$ samples, each containing $N_{\rm obs}$ FRBs at the observed redshifts.
For each FRB we draw a sightline from $p_{s_j}(\mathrm{DM}|z_i)$ and include a $\pm20\%$ error on our adopted Milky Way model.
We then pass each mock catalog through the same pipeline as the data.
The fraction of mock catalogs with a statistic at least as large as the observed one gives the $p$-value, which we quote as a two-sided significance.
Throughout this section, we list the KS significance first, followed by the AD significance in parentheses.

In the two left panels of Figure~\ref{fig:12_DM_percentile} we show the measured percentiles as a function of the fraction of sources.
As already indicated by Figure~\ref{fig:1_direct_overview}, we find that TNG falls below the red diagonal.
For its young population, TNG is in tension with the data at $2.4\sigma$ ($3.1\sigma$).
With the old population, TNG is consistent with the data at $0.4\sigma$ ($0.7\sigma$).
In contrast, Illustris and Simba lie far above the diagonal.
Without an additional local DM component, they underpredict the observed DMs
at $>4\sigma$ for both populations and both statistics.
However, these constraints should be interpreted in light of the limitations detailed in Section~\ref{subsubsec:direct_limitations}.

The detailed shape of the curves is a combination of two effects.
The mean value of TNG is too high and its distribution appears slightly too wide.
The former moves the curve away from the diagonal, and the latter produces an S-shape, which goes first above and then below the diagonal.
The reverse holds for Illustris and Simba.
Their mean values are too low and their distributions too narrow, which pushes both curves above the diagonal.

To separate the effect of the distribution width from its mean, we repeat our measurement after a mean subtraction from both observations and simulations.
We show the resulting curves in the right panels of Figure~\ref{fig:12_DM_percentile}.
All three simulations exhibit an S-shaped curve.
Its direction indicates a distribution function that is slightly too wide for TNG and too narrow for Illustris and Simba (see also Figure~\ref{fig:11_schematic_overview}).
We find that TNG is consistent with the data at $0.8\sigma$ ($0.5\sigma$) for the young and deviates from the data at $1.6\sigma$ ($1.5\sigma$) for the old population.
Illustris and Simba remain in tension with the data.
For the young population we find $3.1\sigma$ ($3.8\sigma$) for Illustris and $3.1\sigma$ ($3.8\sigma$) for Simba.
For the old population the values are $2.8\sigma$ ($3.3\sigma$) and $1.8\sigma$ ($2.2\sigma$), respectively.

We conclude that the mean DM of TNG is too high for the young population, while the old population is consistent with the data.
The S-shape of the TNG curve is slightly visible in Figure~\ref{fig:12_DM_percentile}, but the width of its distribution is not significantly different from the data.
Illustris and Simba underpredict the observed DMs, if no additional local DM component is assumed, mainly because their mean host DM is too low.
In addition, their distributions are too narrow.
We note that unresolved local contributions can only add DM, so the constraints above do not, by themselves, exclude Simba and Illustris (see Section \ref{subsubsec:direct_limitations}).

\begin{figure}[]
    \centering
    \includegraphics[width=\columnwidth]{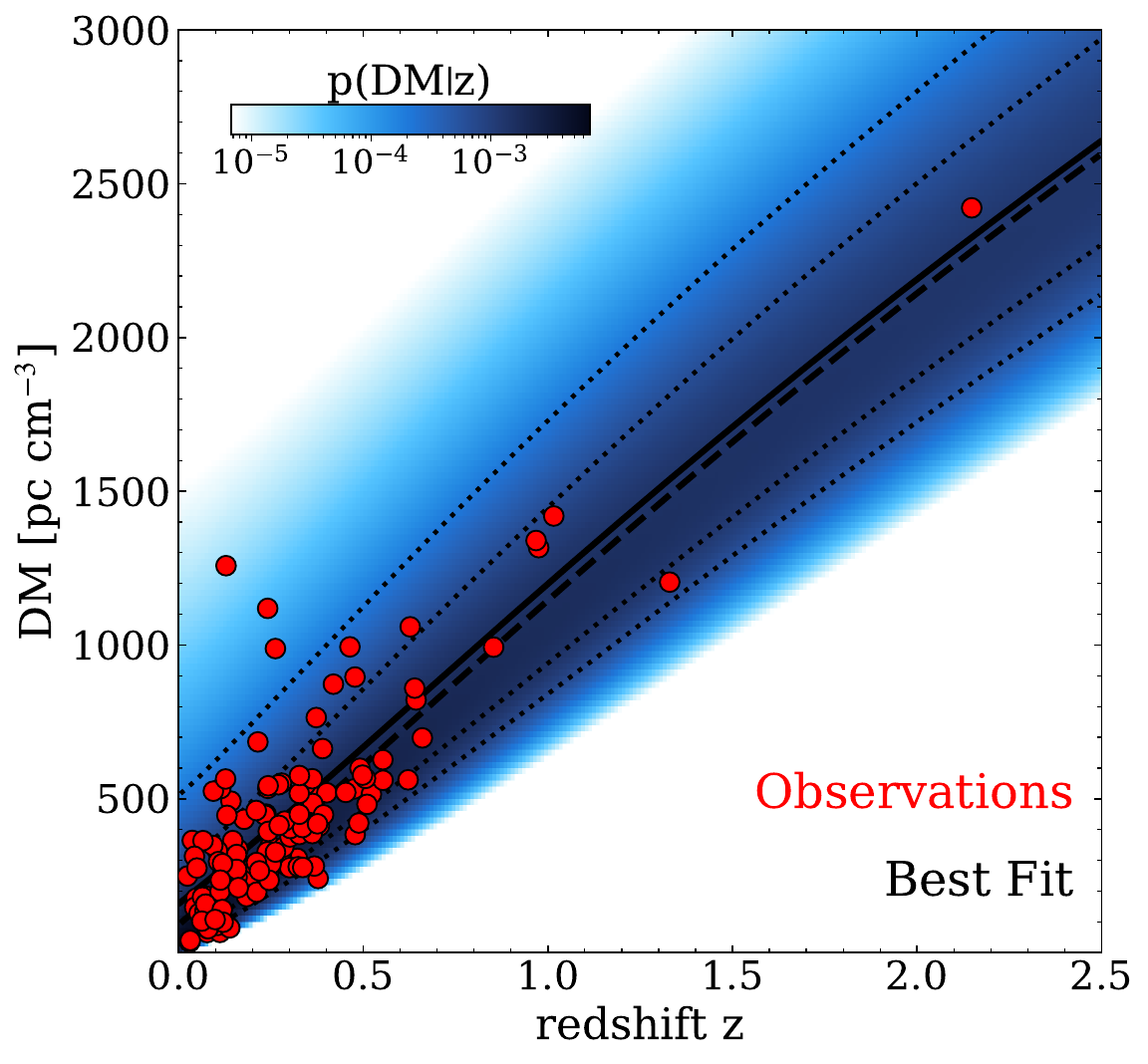}
    \caption{\textbf{Best fit realized with the indirect approach.}
    We show the best fit obtained by optimizing the likelihood of the indirect approach in blue. The solid black line displays the mean and the dashed line the median.
    The dotted lines show the $16/84$ and the $5/95$ percentiles of the fitted DM distribution. 
    The red points correspond to our observed FRB sample.
    \label{fig:13_pdf_indirect_approach}}
\end{figure}

\subsubsection{Limitations}\label{subsubsec:direct_limitations}

A benefit of the direct method is that, by construction, our measurement of the PDF width in the percentile analysis is independent of a shift in the mean.
This implies that a systematic mean bias in the halo component of the Milky Way has no effect on the conclusions that we draw from the direct approach about the variance of the PDF. 
We confirm this by modeling the MW halo as a constant, varying between $0$ and $70\DM$.
As expected, this transformation leaves all curves in the right panels of Figure \ref{fig:12_DM_percentile} unaffected.
The change in the MW's halo is only capable of absorbing (or increasing) the difference between the host mean of the simulations and the true host mean at redshift $z=0$.
In the best case, this transforms the curves in the left panels to the curves in the right panels.
In the worst case, the percentile curves move even further away from the observation. 
Therefore, constraints from the direct approach are insensitive to a systematic mean bias in the MW halo.

A limitation of the direct approach is that in the modeling of the FRB host there could be an additional DM contribution from small scale regions, such as the circumburst medium, that are not resolved by the simulations investigated here. 
Due to the additive nature of the dispersion measure, this additional effect always works against moderate feedback scenarios.
Any additional component will increase the mean of the signal, moving TNG further away from the observations.
In contrast, however, for Illustris and Simba, we in principle can construct an extra component that erases the differences between the simulations and the observations.
Accordingly, our constraints from Section \ref{subsubsec:direct_measurement} should be viewed as lower limits to the moderate feedback scenario.
Constraining the strong feedback case with this methodology requires additional knowledge about the local FRB burst environment.

As we discussed in Section \ref{sec:DMdistribution}, the total extragalactic DM component probes different halo regimes at different redshifts.
At redshifts below $z=0.3$ the host dominates, tracing halo masses between $10^{11}$ and $10^{12.5}\MS$ for a young and between $10^{11}$ and $10^{14}\MS$ for an old progenitor population.
At higher redshifts the cosmic web, in particular the crossing of foreground halos, determines the shape, tracing group masses between $10^{12}$ and $10^{13.5}\MS$.
In principle the cosmic web also probes clusters with masses above $10^{13.5}\MS$.
However, these are imprinted predominantly in the highest $5$ to $10$ percentiles, implying that with our currently small sample we are likely not sensitive enough to the mass regime of large clusters.
Together, we infer that the direct method probes all halo masses from $10^{11}$ to $10^{13.5}\MS$ at once.
Since the current observational sample has most sources below $z=0.5$, the constraints from the direct method have more weight at lower halo masses.


\subsection{Indirect Approach}\label{subsec:indirect}

Following the direct method, we compare our forward-modeled simulations and the observed FRB data with the indirect approach in this section.
As before, we first present the method and our measurement (Section~\ref{subsubsec:indirect_measurement}), followed by a discussion of its limitations (Section~\ref{subsubsec:indirect_limitations}).
Based on that, we describe in Section~\ref{subsubsec:indirect_literature} the indirect method as employed in the literature.

\begin{figure*}[]
    \centering
    \includegraphics[width=1.0\textwidth]{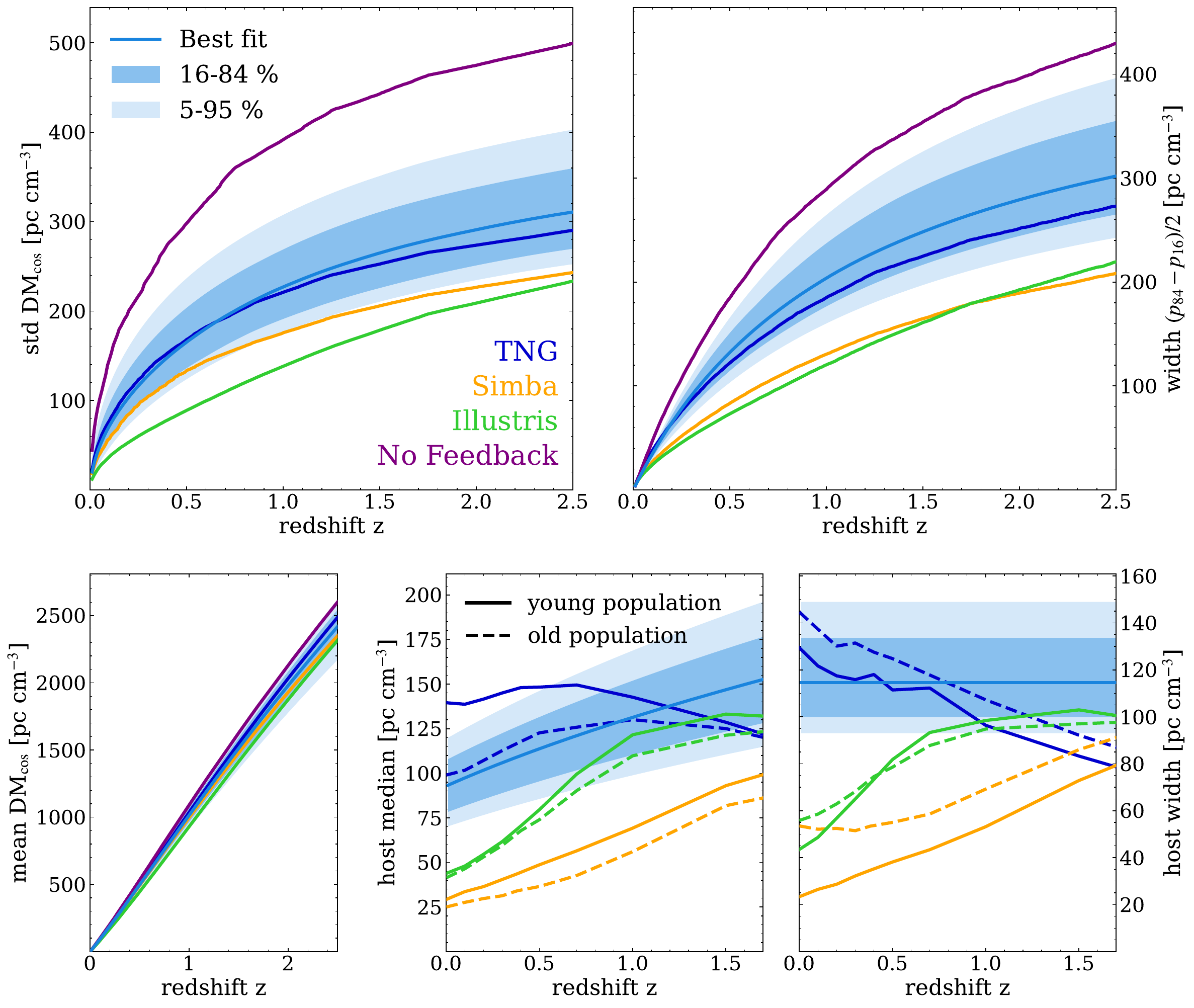}
    \caption{\textbf{The DM distribution probed with the indirect approach.}
    We show our results of the indirect approach. 
    \textbf{Upper panels:} We show the standard deviation (left) and the percentile width (right) of the cosmic DM distribution.
    The light blue line gives the posterior median and the shaded band the $16$th to $84$th percentile range.
    For comparison we show TNG in dark blue, Simba in orange, Illustris in green.
    The case without feedback, in which the electrons perfectly trace the dark matter, is displayed in purple.
    We find that the data are consistent with TNG. 
    In contrast, Illustris and Simba are both too narrow to explain the observed signal.
    As we show in this work, the fact that Simba's variance is located far above the one from Illustris is only due to the uppermost $5$--$10\%$ of DM sightlines.
    This is the underlying reason why in the right panel, in which we show the width, Simba lies further below the observations compared to the left panel.
    \textbf{Lower panels:} We show the mean evolution of the cosmic DM (left), the median evolution of the host DM (middle), and the percentile width evolution of the host DM (right).
    The colors are the same as in the upper panels.
    For the host we also distinguish between a young (solid), and an old population (dashed).
    We find that the host DMs from Simba and Illustris are too low.
    The values obtained from TNG appear to be consistent with the observations, except the median for the young population, which is too high.
    We note that the observed host DM should be interpreted as an upper limit for the simulated one, since additional contributions from small-scale environments, such as the circumburst medium, are not resolved by the simulations.
    \label{fig:14_indirect_exppow}}
\end{figure*}

\subsubsection{Measurement}\label{subsubsec:indirect_measurement}

Here we present the results of the indirect comparison between observations and simulations.
To this end we fit an analytic distribution function, $p\!\left(\mathrm{DM} \,|\, z, \theta\right) = p_{\mathrm{host}}\!\left(\mathrm{DM} \,|\, z, \theta_{\mathrm{host}}\right) * p_{\mathrm{cos}}\!\left(\mathrm{DM} \,|\, z, \theta_{\mathrm{cos}}\right)$, where $p_{\mathrm{host}}\!\left(\mathrm{DM} \,|\, z, \theta_{\mathrm{host}}\right)$ denotes the host and $p_{\mathrm{cos}}\!\left(\mathrm{DM} \,|\, z, \theta_{\mathrm{cos}}\right)$
the cosmic web component, to the observed DMs.
We explain our analytic model in detail in Section~\ref{sec:DMmodel}.

Given our currently limited observational sample size (see Section~\ref{subsec:obs}), we make use of the reduced model for the variance in cosmic DM.
We model the host evolution with a single power-law index of $0.5$ for the median and of $0$ for the half-width, which sits between the moderate (TNG) and strong feedback (Illustris, Simba) cases.
\citet{Konietzka_2025} showed that the effect of the evolution of the dispersive electron fraction $f_{eb}(z)$ is subdominant to changes in its value at redshift $0$.
Therefore, we approximate $f_{eb}(z)\approx f_{eb,0}$.
In addition, we set $\Omega_m$ and $\Omega_\Lambda$ to the Planck values \citep{Planck_2018}, such that we are left with four free parameters.

For the contribution from the cosmic web, we use the amplitude $\mathcal{A}_c = \mathcal{A}\,\Omega_b\,H_0\,f_{eb,0}$ of the mean evolution, as well as the amplitude of the cosmic standard deviation, denoted as $\sigma_c$.
For the host, we infer the median, $\tilde{\mu}_{\mathrm{h}}$, and the half-width between the $16$th and $84$th percentile, $\tilde{\sigma}_{\mathrm{h}}$, as free parameters\footnote{We define $\sigma_c$ as the standard deviation of the cosmic DM distribution at redshift $z = 1$.
Note that this is just a calibration choice of the model.
Changing this redshift corresponds to a reparameterization that (at the sub-percent level) does not affect the inferred posterior.
We choose $z = 1$ because it makes $\sigma_c$ easy to read off from Figure~\ref{fig:14_indirect_exppow}.}.

Assuming that the FRB observations are independent, we write the posterior as
\begin{equation}
p(\theta \,|\, \mathrm{DM}) \propto \prod_{i=1}^{N_{\mathrm{obs}}} p\left(\mathrm{DM}_{i} \,|\, z_i, \theta\right) \cdot \pi(\theta),
\end{equation}
with the number of FRB observations, $N_{\mathrm{obs}}$, the prior $\pi(\theta)$ and the free parameters $\theta = \left(\mathcal{A}_c,\, \sigma_c,\, \tilde{\mu}_{\mathrm{h}},\, \tilde{\sigma}_{\mathrm{h}}\right)$.

We sample the posterior with the nested sampling code \textsc{dynesty} \citep{Speagle_2020_dynesty}, using flat priors on all four parameters.
The prior on $\mathcal{A}_c$ corresponds to $0.70 \le f_{eb,0} \le 0.88$, widened on both sides by the Planck $1\sigma$ uncertainty on $\Omega_b H_0$ of $1\%$.
For $\sigma_c$ we allow values between $80$ and $530\DM$.
This range extends beyond the range spanned by Illustris and the no feedback case.
The host median and half-width at $z=0$ are restricted to $10$ to $400\,\mathrm{pc\,cm^{-3}}$.

Quantitatively, we compare the simulations to the observations using the percentile half-width at $z=0.3$ as our main statistic, for two reasons.
First, the mean redshift of our sample is around $0.3$, so the fit is constrained best by the data there.
Second, we find that the half-width is more robust than the standard deviation.
This is especially relevant for Simba (see below and Section~\ref{subsec:foreground_halos}).

Since the simulations differ in cosmology and in the fraction of dispersive electrons, $f_{eb}$ (see also Figure~\ref{fig:3_mean_DM_theory_sim}), we repeat the comparison after dividing out the amplitude of the mean cosmic DM, for the fit and for each simulation.
This allows us to get a better understanding of the distribution function of cosmic baryons, without the overall effect of $f_{eb}$.
In this context, in all panels that show the cosmic standard deviation, we renormalize all curves such that their amplitudes $\mathcal{A}_c$ are the same.
This ensures that the differences in $f_{eb}$ between the simulations are not imprinted onto these panels. 
Throughout this section, we list the deviation between observations and simulations in terms of the half-width first, followed by the normalized half-width in parentheses.
Deviations that lie above the observations are denoted with a positive sign, and those that lie below are indicated with a negative one.  

We show the results of the indirect approach with respect to the cosmic web in Figures~\ref{fig:13_pdf_indirect_approach} and \ref{fig:14_indirect_exppow}, in light blue.
In Figure~\ref{fig:14_indirect_exppow} we also display the results from the simulations, shown in blue for TNG, in green for Illustris and in orange for Simba.
In addition, we show in purple the variance that we would obtain if electrons were a perfect tracer of dark matter, labeled as no feedback.

We see that the data are consistent with TNG at the $1\sigma$ level, with a deviation of $-0.3\sigma$ ($-0.6\sigma$).
In contrast, Illustris and Simba are both too narrow to explain the observed signal.
We find a tension between simulations and the data at $-3.6\sigma$ ($-3.5\sigma$) for Illustris and at $-2.7\sigma$ ($-3.3\sigma$) for Simba.
The no feedback case is too wide and disagrees with the FRB observations at $+3.2\sigma$ ($+3.0\sigma$).

We note that for Simba the result depends on the statistic.
As one can infer from the upper left panel of Figure~\ref{fig:14_indirect_exppow}, Simba's standard deviation lies between the lower $1\sigma$ and $2\sigma$ edges of the measurement, while its percentile width falls outside the $2$--$3\sigma$ bounds.
As we have shown in this work (see Section~\ref{subsec:cosmicweb}), the fact that Simba's variance is located far above the one from Illustris is only due to the uppermost $5$--$10\%$ of DM sightlines.
With our current limited sample of $\sim 100$ FRBs we are not sensitive enough to probe this high DM tail of the DM distribution, which is necessary to trust the inference of the standard deviation.
In addition, our fit is likely to assign this tail to the host.
We therefore recommend interpreting the differences between simulations and observations with the percentile half-width instead.

We also test the measurement of the host parameters against the simulations (see lower panels in Figure~\ref{fig:14_indirect_exppow}).
At low redshift, we find that the host DMs of Simba and Illustris underestimate the observations for both cases, the host tracing a young or an old stellar population.
In contrast, the host median of the young population in TNG lies above the observed one up to $z\approx0.7$.
The host median of the old population in TNG and the host half-widths of both TNG populations are consistent with the observations.
However, as already noted previously, the difference in the host DM between observations and the strong feedback scenarios can be accounted for with an additional circumburst medium.
The observed host DM should therefore be interpreted as an upper limit for the simulated host DM.
This implies a tension between the young population in TNG and the observations, with TNG containing too much gas within its host halos.

We emphasize that an advantage of the indirect method is that it models the host and the cosmic web separately.
This allows us to study both contributions and their different mass regimes independently.
For the host, the indirect method traces halo masses from $10^{11}$ to $10^{12.5}\MS$ for a young and from $10^{11}$ to $10^{14}\MS$ for an old progenitor population.
The cosmic web component is shaped by halos with masses from $10^{12}$ to $10^{13.5}\MS$.
Since the most massive clusters predominantly affect the uppermost $5$ to $10\%$ of sightlines, the currently small observational sample is likely not sensitive to the mass regime above $10^{13.5}\MS$.


\subsubsection{Limitations}\label{subsubsec:indirect_limitations}

As for the direct method, we do not explicitly account for a possible contribution of the circumburst medium in the indirect method. 
This leads us to two different scenarios, which we cannot distinguish with the current sample size.
First, if the additional term behaves similarly to the host DM contribution, it can be absorbed into the host PDF, allowing us to interpret the cosmic web measurement.
Our inference of the host DM would then correspond to an upper limit.
Second, if the extra term has a different shape and evolution compared to the host PDF, we would misinterpret the local DM as a cosmic one, or our host model would try to account for the additional term without having the right functional form.
In contrast to the direct method, this can lead to a high or low bias on the inferred cosmic web and host measurement.
When comparing FRB feedback measurements to other data, this uncertainty should be kept in mind.

\begin{figure}[]
    \centering
    \includegraphics[width=\columnwidth]{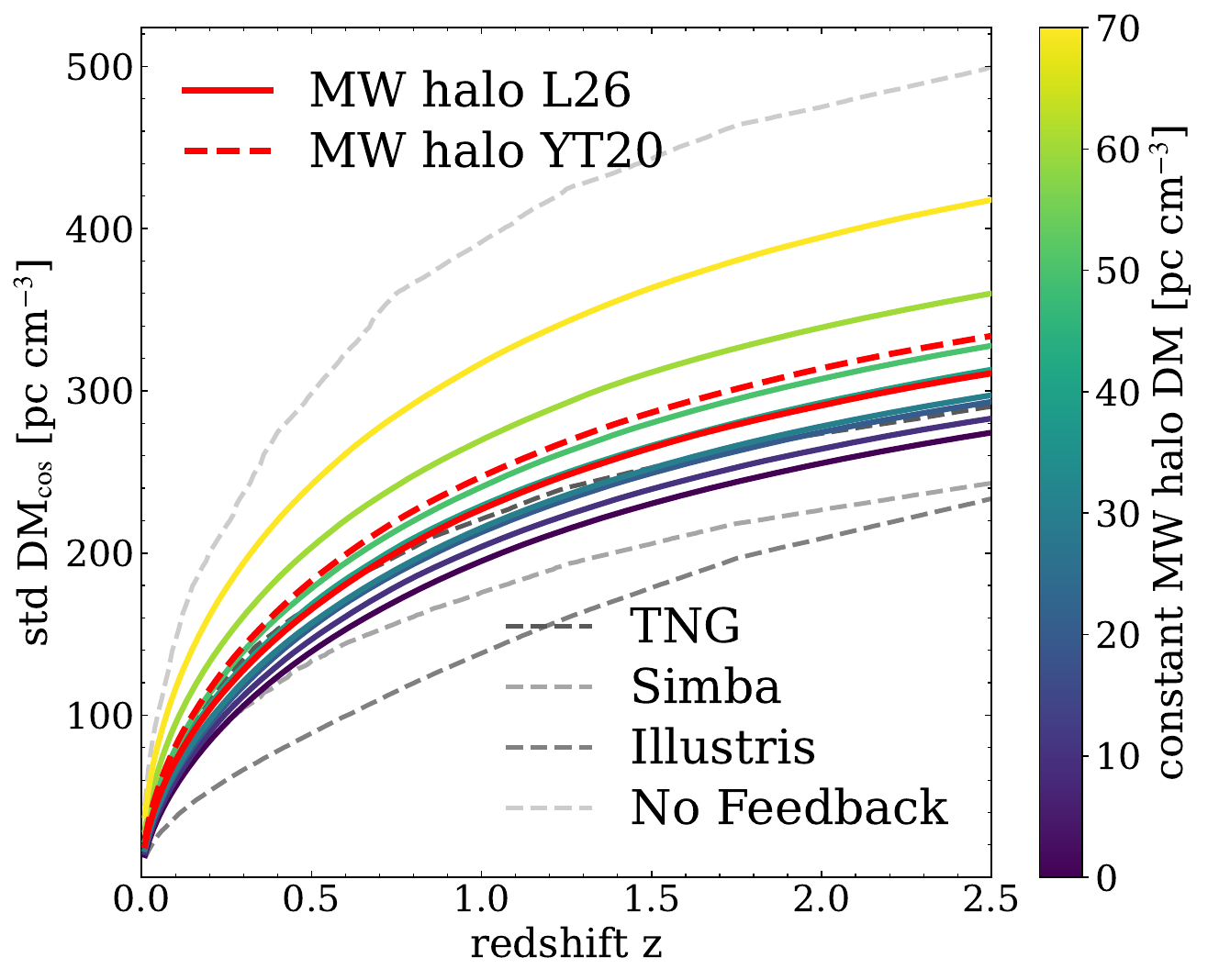}
    \caption{\textbf{The effect of changing the Milky Way halo contribution on the indirect method.}
    We show the standard deviation of the cosmic DM inferred with the indirect method for a constant Milky Way halo contribution between $0$ and $70\DM$.
    The grey dashed lines show TNG, Simba, Illustris, and the case without feedback.
    Increasing the assumed halo contribution from $0$ to $70\DM$ greatly amplifies the inferred standard deviation, resulting in a shift larger than the difference between TNG and Illustris.
    We also show in red the results obtained when using the models of \citet[][solid]{Lucchini_2026} and  \citet[][dashed]{YT_2020}. 
    \label{fig:15_indirect_MWhalo}}
\end{figure}

\begin{figure*}[]
    \centering
    \includegraphics[width=\textwidth]{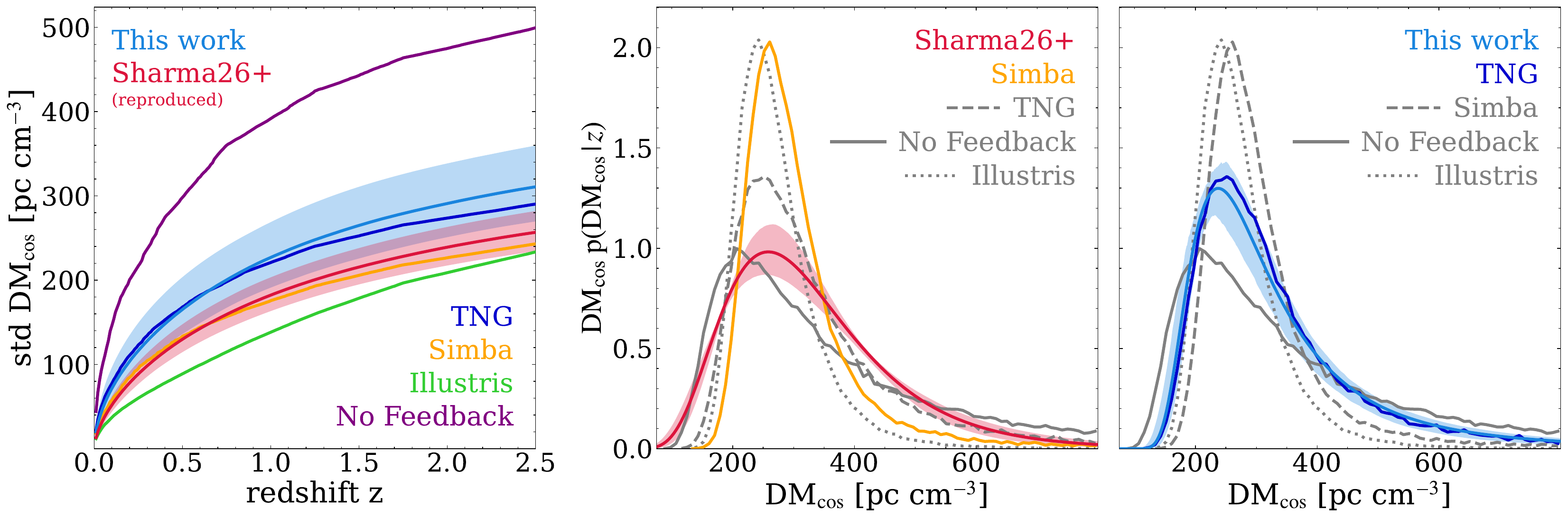}
    \caption{\textbf{Biases affecting the results inferred from the indirect method.}
     \textbf{Left panel:} We show the standard deviation of the cosmic DM as a function of redshift.
    This is the same panel as the upper left panel in Figure~\ref{fig:14_indirect_exppow}.
    The light blue line and band show the fit of this work, based on the exp-pow PDF and an evolving host.
    The red line and band show our reproduction of the model choices of \citet{Sharma_2026}, a lognormal PDF and a host DM that is constant in the rest frame.
    The simulations are shown in dark blue (TNG), orange (Simba), green (Illustris) and purple (no feedback).
    With the lognormal PDF, the inferred standard deviation follows Simba, while with the exp-pow PDF it follows TNG.
    We conclude that changing the analytic model to our new model, which has the same complexity but is more consistent with the simulations, has a notable effect on the inferred results.
    \textbf{Middle panel:}
    We show the best-fit cosmic PDF of \citet{Sharma_2026}, calculated from the posterior values of their Extended Data Table 3, together with the simulated cosmic PDFs at redshift $0.3$.
    Simba is highlighted in orange, the other simulations are shown in gray.
    Although the inferred standard deviation is consistent with Simba, the full PDF differs from the one of Simba.
    The reason is that the left panel compresses each PDF into a single statistic, its standard deviation. 
    \textbf{Right panel:} Same as the middle panel, but for the new model of this work (exp-pow PDF and evolving host, light blue), with TNG highlighted in dark blue.
    In this case, the standard deviation view and the full PDF agree: the fitted PDF follows the one of TNG most closely, in both the core and the tail.
    We therefore note that conclusions drawn from the indirect method are sensitive to the choice of the analytic fitting function and the comparison statistics. 
    We find that interpretations which are based on the percentile width are more reliable than those based on the variance.
    \label{fig:16_indirect_lognorm}}
\end{figure*}

Another limitation of the indirect method is its sensitivity to a systematic mean bias in the halo component of the Milky Way.
Varying the MW halo between $0$ and $70\DM$ shifts the inferred cosmic DM variance by an amount comparable to the difference between the moderate (TNG) and strong (Illustris) feedback models.
We show the effect of the MW on the indirect method in Figure~\ref{fig:15_indirect_MWhalo}.

Finally, the indirect method requires an assumption about the shape of the cosmic and host DM PDFs, since the data constrain only two parameters per component.
This assumption matters most for the cosmic DM, for which the information about the most massive clusters lies in the uppermost $5$ to $10\%$ of sightlines, i.e., in the high-DM tail of the PDF.
Our exp-pow PDF reproduces this tail in the cosmological simulation suites, whereas a lognormal PDF does not (see Figure~\ref{fig:5_pdf_z05} and \citealt{Konietzka_2025}).
Since the lognormal PDF is nevertheless a common choice in the literature \citep[e.g.,][]{Reischke_2025, Sharma_2026}, we quantify how much the assumed shape affects the inference by repeating our fit with a lognormal distribution function.
The details of this additional analysis are outlined in Section~\ref{subsubsec:indirect_literature}.
Here, we only note that the inferred standard deviation is sensitive to this choice, while the half-width is less affected. 
All results quoted in this work are based on the exp-pow PDF.

\subsubsection{The Indirect Method in the Literature}\label{subsubsec:indirect_literature}

The indirect approach has been applied before by \citet{Reischke_2025} and \citet{Sharma_2026}.
As illustrated in Figure~\ref{fig:10_overview_approaches}, these studies also fit an analytic model for $p(\mathrm{DM}|z)$ to the observed FRBs, but their analysis differs from our approach in three ways.
First, the shape of the cosmic PDF is assumed to be lognormal.
Second, the host DM is constant in the rest frame, so that the observed host DM scales as $(1+z)^{-1}$.
Third, the variance of the cosmic DM is computed from a halo model for the electron-electron power spectrum $P_{ee}(k,z)$ via equation~(\ref{eq:varDMcosmic}), and the comparison with simulations takes place in terms of suppression of the matter power spectrum.
In contrast, our indirect method (Section~\ref{subsubsec:indirect_measurement}) compares the forward-modeled DMs with the best-fit analytic model directly in the \mbox{DM--redshift space}.

\citet{Reischke_2025} compute the power spectrum from a halo model \citep{Mead_2020} calibrated to the BAHAMAS simulations \citep{McCarthy_2017}.
They find a preference for strong feedback and reject a scenario without feedback.
\citet{Sharma_2026} use the BCemu emulator \citep{Giri_2021, Schneider_2015, Schneider_2019} and find a suppression of the matter power spectrum that agrees with Simba at $<1\sigma$, with $89\%$ confidence in feedback stronger than in TNG.

To test how the lognormal PDF and the rest-frame host affect these conclusions, we repeat our fit with both choices (red curve in the left panel of Figure~\ref{fig:16_indirect_lognorm}).
For both their sample of $114$ FRBs and ours, we recover the result of \citet{Sharma_2026}: the standard deviation of Simba agrees with the measurement, and TNG lies $1$ to $2\sigma$ above it.
With our model (light blue), the conclusion is reversed: TNG agrees with the measurement at $<1\sigma$, while Simba lies $1$ to $2\sigma$ below it (Section~\ref{subsubsec:indirect_measurement}).
Both models have the same complexity, but the approach presented in this work is more consistent with the simulations.
The exp-pow PDF describes the simulated cosmic DMs better than the lognormal (see Figure~\ref{fig:5_pdf_z05} and \citealt{Konietzka_2025}), and a host DM that is constant in the rest frame is inconsistent with simulations (see Section~\ref{subsec:hosthalo} and \citealt{Konietzka_2026a}).
Since the variance of the cosmic DM is an integral over the electron power spectrum (equation~\ref{eq:varDMcosmic}), we highlight that this difference carries over directly to the inferred suppression of the matter power spectrum.

We find that the agreement between Simba and the lognormal fit with a non-evolving host holds only for the standard deviation.
In the middle panel of Figure~\ref{fig:16_indirect_lognorm} we show the best-fit cosmic PDF of \citet{Sharma_2026} at $z=0.3$, calculated from the posterior values in their Extended Data Table 3, together with the simulated PDFs.
The core of this PDF is considerably wider than that of Simba and lies between TNG and the no-feedback case.
The standard deviation compresses the PDF into a single number, such that the two distributions can agree in this statistic while their shapes differ.
In contrast, our exp-pow fit follows TNG in both the core and the tail (right panel), in line with its standard deviation.

Furthermore, we find that the percentile half-width is much less sensitive to the model choice.
For the lognormal PDF and the rest-frame host, TNG lies at $-0.9\sigma$ ($-0.8\sigma$). 
In contrast, Simba is in tension with observations at $-3.6\sigma$ ($-3.6\sigma$).
For our model, the corresponding values are $-0.3\sigma$ ($-0.6\sigma$) and $-2.7\sigma$ ($-3.3\sigma$).
In terms of the half-width, both models thus favor TNG over Simba.
The two statistics differ because the standard deviation of Simba is dominated by the uppermost $5$ to $10\%$ of sightlines (Section~\ref{subsec:cosmicweb}), which the current sample of observed FRBs does not constrain.
This also supports our choice of the half-width as a main statistic.

The comparison also explains why the FRB feedback measurement has been related to galaxy clusters.
The standard deviation of the cosmic DM is most sensitive to halos with masses $\gtrsim 10^{14}\MS$ (Section~\ref{subsec:foreground_halos}), and so is the power spectrum from which it is computed.
Accordingly, \citet{Sharma_2026} find that their measurement is sensitive to halos with masses of $10^{13.5}$ to $10^{15}\MS$.
Current samples, however, mainly constrain the core of the PDF, which depends on groups with masses of $10^{12}$ to $10^{13.5}\MS$ (Section~\ref{subsec:foreground_halos}).
The variance is then not measured directly, but follows from the core through the assumed shape of the PDF.
We therefore caution against over-interpreting constraints that are inferred from the variance of the DM distribution.

\subsection{Combined Constraints}\label{subsec:combined_constraints}

Taken together, our direct and indirect constraints do not favor a simple ordering of the simulations according to a single overall feedback strength.
Instead, the preferred redistribution of baryons appears to depend on halo mass.

Halo masses of approximately $10^{11}$ to $10^{12.5}\MS$ are probed by the host contribution.
In this regime, the median DM of the young population in TNG is too high.
The half-width of the TNG distribution is consistent with the data, as are both the median and the half-width of the old population in TNG, which extends to higher halo masses.
The host DMs of Illustris and Simba lie below the observations in terms of the distribution's median and half-width for both populations.
However, an additional contribution from small-scale environments, such as the circumburst medium, which are not resolved by the simulations, could account for this difference and would bring TNG in tension with the observations (see Sections~\ref{subsubsec:direct_limitations} and \ref{subsubsec:indirect_limitations}).
The observed host DM is therefore an upper limit for the simulated one, which leaves the results regarding TNG as the main constraint in this mass range.
We conclude that TNG provides an upper bound on the ionized gas in host halos.

If interpreted in terms of feedback, this suggests that halos in this mass range retain less ionized gas than in TNG.
This regime is, however, primarily controlled by stellar feedback and by the partition of gas between the ionized CGM and the ISM.
In particular, the lower free-electron content of Illustris does not necessarily imply that it contains less total gas at these halo masses, since a larger fraction of its gas resides in the dense ISM, which is treated as primarily cold in our analysis.
The low-mass FRB constraints should therefore be interpreted as constraints on the distribution and thermodynamic phase of halo gas, rather than on the total amount of gas alone.

A different picture emerges at intermediate halo masses.
Between approximately $10^{12}$ and $10^{13.5}\,\MS$, which are probed by the core of the cosmic DM distribution, we find that the observations are consistent with TNG at $<1\sigma$, while Illustris and Simba predict systematically lower electron fractions and differ from the observations at the $2$ to $3\sigma$ level.
The no feedback case is too wide at $\sim 3\sigma$.

This is the halo-mass range in which the different AGN prescriptions begin to dominate the baryon distribution.
In Illustris, the low-accretion-rate radio mode efficiently removes gas from group-scale halos, producing the well-known deficit in halo gas fractions around $10^{13}$ to $10^{14}\,\MS$ \citep{Genel_2014}.
In Simba, the onset of the bipolar jet mode produces particularly strong baryon evacuation around $10^{12}$ to $10^{13}\,\MS$ \citep{Sorini_2022}.
Our FRB constraints therefore disfavor, within the precision of the current data, AGN prescriptions that evacuate as much ionized gas from these halos as the Illustris radio mode or the Simba jet mode.
Instead, they favor a situation closer to TNG, in which AGN feedback remains sufficiently effective to quench massive galaxies but retains a larger fraction of the baryons within their halos.

The interpretation becomes less robust toward the highest halo masses, $10^{13.5}$ to $10^{15}\,\MS$.
We show in Section~\ref{subsec:foreground_halos} that the sensitivity of the current FRB sample to halos above $10^{13.5}\,\MS$ is concentrated in the high-DM tail of the cosmic web distribution.
Halos of $\sim10^{13.5}\,\MS$ become relevant primarily within the upper $\sim10\%$ of the PDF, while halos above $10^{14}\,\MS$ are probed predominantly by the upper $\sim2\%$.
With the present FRB sample, these percentiles are only sparsely populated and are particularly sensitive to the assumed functional form of the DM distribution in the indirect method.
We therefore conclude that constraints above approximately $10^{13.5}\,\MS$ are substantially more model dependent than those at lower halo masses.
Consequently, the apparent agreement or disagreement between individual simulations in this regime should not yet be interpreted as a precise measurement of the efficiency of cluster-scale AGN feedback.

Our results differ from those in the literature.
\citet{Reischke_2025} report a preference for strong feedback.
\citet{Sharma_2026} find a preference for feedback stronger than in TNG, and agreement with the strong feedback in Simba.
They also argue that the current sample of FRBs is probing the gas distribution in clusters with masses beyond $10^{13.5}\MS$.
In contrast, our constraints favor the moderate feedback of TNG and disfavor Simba.
We also argue that the halo mass regime beyond $10^{13.5}\MS$ cannot be reliably probed, given the current sample size of localized FRBs.
We discuss the details of this discrepancy in Section~\ref{subsubsec:indirect_literature}.

We close with the implications of our results for future simulations.
The next generation of galaxy-formation models should ideally not be constructed by simply increasing or decreasing the normalization of a single feedback prescription.
Instead, the efficiency with which feedback redistributes baryons should vary appropriately with halo mass and feedback channel.
At low halo masses, the stellar-feedback model needs to reproduce the partition of baryons between the ISM, the ionized CGM, and the material expelled beyond the halo.
At high halo masses, the AGN model should quench massive galaxies without evacuating the very large fraction of halo gas produced by the Illustris radio mode or the Simba jet implementation.
Calibrating future models not only against stellar masses and star-formation rates, but also against halo gas fractions and radial electron-density profiles is a promising route forward.
This would directly constrain how much gas feedback removes from halos and on which scales that gas is deposited.

\section{Conclusions}\label{sec:conclusions}

In this work, we use fast radio bursts (FRBs) as probes of baryonic feedback.
Our main findings are summarized below.
We note that the concluding section of \citet{Konietzka_2026a} provides a detailed summary of the host~DM.

\begin{enumerate}[wide=0pt, listparindent=0pt, itemsep=1em]

\item \textbf{Simulating dispersion measures}

We forward model dispersion measure (DM) distributions in three cosmological hydrodynamical simulations, TNG, Illustris, and Simba.
Our forward model includes all extragalactic contributions to the DM, namely the host environment, the intergalactic medium, and foreground halos intervening along the line of sight.
For more details see Sections~\ref{sec:forwardmodel} and~\ref{sec:DMdistribution}.

\begin{enumerate}[label=\arabic{enumi}.\arabic*, leftmargin=*, labelindent=0pt, labelsep=0.5em, itemsep=0.5em, topsep=0.5em]

\item We show that the shape of the DM distribution reveals the characteristics of the underlying baryonic feedback.
Stronger feedback, as implemented in Illustris and Simba, redistributes gas more aggressively beyond halos, producing a smaller variance in the cosmic DM PDF and a lower host DM than the moderate-feedback TNG model.

\item Within the cosmic web, the two lowest moments of the DM distribution function are carried by different gas regimes.
The mean of the DM-redshift relation is set by diffuse, low-density environments, such as filaments and voids.
In contrast, the variance and width are mainly driven by crossings of foreground halos. 

\item The cosmic DM PDF probes two halo mass regimes in two different parts of the distribution function.
The core, which is well described by the percentile width, is sensitive to halos with masses ranging from $10^{12}$ to $10^{13.5}\MS$.
Halos above $10^{13.5}\MS$ only affect the highest $10$~percent of sightlines, the high-DM tail.
Those above $10^{14} \MS$ affect only the uppermost $5\%$.
We identify the percentile width as a more robust statistic than the variance, since the variance is dominated by the tail, a regime that current FRB samples cover only sparsely.

\item The host samples low halo masses of $10^{11}$ to $10^{12.5}\MS$ for a young population, and of $10^{11}$ to $10^{14}\MS$ for an old population.
As a result of the different mass regimes, cosmic and host DM order the strength of feedback models differently: the host DMs place Simba below Illustris, while the variance of the cosmic contribution reverses that ordering.

\item We present a novel model for the cosmic DM distribution function, $p({\rm DM}|z)$, that describes all investigated physical models simultaneously, across the redshift range from $0$ to $2.5$.
For details, see Section~\ref{sec:DMmodel}.
\end{enumerate}

\item \textbf{Comparison with observations}

We compare our simulated dispersion measures (DMs) with observed FRBs in two complementary ways.
The direct approach performs the comparison directly without assuming a functional form for the underlying distributions, preserving the combined host and cosmic web signal in a model-agnostic way.
The indirect approach fits a parameterized distribution function to the observations for each component (host and cosmic) and contrasts the simulations with the best-fit model.
See Figure~\ref{fig:10_overview_approaches} for an overview, and Section~\ref{sec:comparison} for more details.
We derive the following results.

\begin{enumerate}[label=\arabic{enumi}.\arabic*, leftmargin=*, labelindent=0pt, labelsep=0.5em, itemsep=0.5em, topsep=0.5em]

\item Both approaches, direct and indirect, are affected by systematic uncertainties. These include the amount of DM arising from the Milky Way (mainly indirect method), DM contributions from small-scale environments that the simulations do not resolve, such as the circumburst medium (mainly direct method), as well as the assumed shape and model for the extragalactic DM PDF (indirect method). 

\item Halo masses from $10^{11}$ to $10^{12.5}\MS$ are probed by the host. 
Since small-scale environments, which are not resolved by the simulations, can only increase the host DM, we find that TNG provides an upper bound on the ionized gas in these halos.

\item The cosmic web constrains gas fractions in halos with masses between $10^{12}$ and $10^{13.5}\MS$.
In this regime, the observations are consistent with TNG at less than $1\sigma$, but disfavor an extreme gas redistribution: Simba and Illustris, with strong feedback models, are in tension with the observations at the $2$--$3\sigma$ level.
A no-feedback scenario is in disagreement with the data at the $3\sigma$ level.

\item The constraints above $10^{13.5}\MS$ stem from the sparsely sampled high-DM tail and the assumed distribution function.
Given the current sample size of localized FRBs, we argue that this halo mass regime cannot be reliably probed.

\item Our results differ from those of previous FRB studies, which report a preference for strong feedback.
We demonstrate that this discrepancy results from three modeling choices: a lognormal cosmic DM PDF, a host DM that is constant in its rest frame, and the use of the standard deviation as the main statistic.
The hydrodynamical simulations examined in this study do not support these choices.

\end{enumerate}
\end{enumerate}

Our constraints should be placed in the context of other baryon tracers.
Stacked measurements of the kSZ effect around DESI galaxies reveal gas that is more extended than the dark matter and point towards strong feedback models, like Illustris \citep{Hadzhiyska_2025}.
The study of eROSITA gas fractions and the joint analyses of X-rays with kSZ profiles indicate enhanced gas expulsion that only the very strong feedback variants of current simulations reproduce \citep{Popesso_2026, Siegel_2026}.

There are two main reasons why we do not regard the differences between our results and the kSZ and X-ray measurements as a contradiction.
First, the masses probed by the individual tracers differ. 
With the current sample size of localized FRBs, we show that the cosmic DM distribution function is sensitive to halo masses ranging from $10^{12}$ to $10^{13.5}\MS$.
In contrast, the kSZ measurements are dominated by halos with masses of around $10^{13.5}\MS$, and X-ray surveys are limited to the highest cluster masses, $\gtrsim10^{13.5}\MS$.
Second, the individual observables characterize different regimes. 
The kSZ signal is dominated by halos with redshifts above $z\simeq0.4$, whereas the mean redshift of our current FRB sample is about $0.3$.
X-ray observations are most sensitive at low redshifts, but they detect only the hot gas phase. In contrast, the FRB DMs measure the total electron column density, regardless of temperature.

Larger and more uniformly selected FRB samples are essential to strengthen the constraints presented here. In particular, such samples are needed to populate the high-DM tail, which contains the information on halos above $10^{13.5}\MS$.
With such data, our framework will enable us to use FRBs to study feedback across the full spectrum of halo masses, ranging from the regime of their hosts, where stellar feedback dominates, to the groups and clusters, where AGNs take over. 
This will put FRBs on an equal footing with kSZ and X-ray observations.


\section*{Data and Code Availability}\label{sec:data_access}

The data and code used to derive the results presented in this work are available upon reasonable request.

\section*{Acknowledgements}

The analysis presented in this paper was performed on the FASRC Cannon cluster supported by the FAS Division of Science Research Computing Group at \mbox{Harvard University}.
Support for VS and OZ was provided by Harvard University through the Institute for Theory and Computation Fellowship.
DJE's contributions were supported by U.S. Department of Energy grant DE-SC0007881 and as a Simons Foundation Investigator.
LH and VS acknowledge support from the Simons Foundation through the Learning the Universe Project.

We acknowledge the use of ChatGPT (OpenAI), Claude (Anthropic), Perplexity (Perplexity AI), DeepL Write, and DeepL Translate (DeepL SE) for assistance in editing this manuscript, translation support, and in generating analysis scripts and code snippets.

Furthermore, this work was aided by the following software packages: \textsc{numpy} \citep{numpy_ndarray, numpy_Harris_2020}, \textsc{scipy} \citep{scipy_Virtanen_2020}, \textsc{matplotlib} \citep{Hunter_matplotlib}, \textsc{numba} \citep{Lam_Numba}, \textsc{healpy} \citep{Gorski_2005_healpy, Zonca2019_healpy}, \textsc{astropy} \citep{Astropy_2013, Astropy_2018, Astropy_2022}, \textsc{tqdm} (\href{https://tqdm.github.io/}{https://tqdm.github.io/}), and \textsc{h5py} (\href{http://www.h5py.org/}{http://www.h5py.org/}).

\bibliography{bibliography}{}
\bibliographystyle{aasjournal}



\end{document}